\newif\ifspringer
\springertrue
\ifspringer
  \documentclass[pdflatex,iicol,sn-mathphys-num]{sn-jnl}
\else
  \documentclass[10pt,a4paper,twocolumn]{article}
  \usepackage[a4paper,top=19mm,bottom=19mm,left=16mm,right=16mm,columnsep=5.5mm]{geometry}
  \usepackage[T1]{fontenc}
  \usepackage{lmodern}
  \usepackage[numbers,sort&compress]{natbib}
  \usepackage[font=small,labelfont=bf]{caption}
\fi
\usepackage{amsmath,amssymb,graphicx,bm,mathrsfs,booktabs}
\usepackage{microtype}
\ifspringer\else\usepackage[hidelinks]{hyperref}\fi
\graphicspath{{figures/}{./}}
\newcommand{\dd}{\mathrm{d}}
\newcommand{\ee}{\mathcal E}
\newcommand{\eps}{\varepsilon}
\newcommand{\Id}{\mathbb I}
\newcommand{\K}{\mathbb K}
\newcommand{\RR}{\mathscr R}
\newcommand{\TE}{\mathrm{TE}}
\newcommand{\TM}{\mathrm{TM}}
\newcommand{\Li}{\operatorname{Li}}
\newcommand{\Tr}{\operatorname{Tr}}
\allowdisplaybreaks[1]
\newcommand{\ManuscriptAbstract}{We study the zero-temperature Casimir--Lifshitz interaction between
finite dispersive dielectric slabs in the parity-even photon sector of
the minimal Standard-Model Extension that is nonbirefringent in vacuum
at first order. The same Lorentz-violating background fills the slabs
and the gap, with the intrinsic material response and geometry held fixed.
For a uniaxial background normal to the interfaces, the fractional linear
corrections to the energy and pressure are $\lambda G_E$ and $\lambda G_P$,
where $\lambda$ is the longitudinal eigenvalue of the background tensor.
We prove the optimal bounds $1<G_E,G_P<3$ for passive dielectrics,
including dissimilar slabs, under the stated regularity assumptions.
Although the relative response can exceed the ideal-mirror value of 2,
the magnitude of the linear correction to either observable is strictly
smaller than that for ideal mirrors at the same separation. The two
endpoints of the relative bounds are approached in different ordered
limits of contrast, thickness, and retardation. For identical single-resonance
dielectrics, the strictly dilute response increases with thickness at
finite retardation, whereas finite contrast can produce intermediate
extrema. A cubic susceptibility expansion, independently derived using
the electromagnetic Green tensor, identifies the competing contributions.
Rotational covariance fixes the linear angular dependence and the
interaction torque. The results distinguish fractional enhancement
from the magnitude of the electromagnetic signal relevant to tests of
Lorentz symmetry.}
\begin{document}
\title{Casimir--Lifshitz response to Lorentz violation in finite dielectric slabs}
\ifspringer
 \author*[1]{\fnm{C. A.}\sur{Escobar}}\email{carlos.escobar@xanum.uam.mx}
 \affil*[1]{\orgdiv{Departamento de F\'isica},\orgname{Universidad Aut\'onoma Metropolitana-Iztapalapa},\orgaddress{\city{Ciudad de M\'exico},\country{M\'exico}}}
\else
 \author{C. A. Escobar\\[2pt]
 \small Departamento de F\'isica, Universidad Aut\'onoma Metropolitana-Iztapalapa\\
 \small Ciudad de M\'exico, M\'exico\\
 \small \texttt{carlos.escobar@xanum.uam.mx}}
 \date{}
\fi
\ifspringer
\abstract{\ManuscriptAbstract}
\keywords{Lorentz violation, Standard-Model Extension, Casimir--Lifshitz interaction, dispersive dielectrics}
\maketitle
\else
\twocolumn[\begin{@twocolumnfalse}
\maketitle
\begin{abstract}\ManuscriptAbstract
\end{abstract}
\noindent\small\textbf{Keywords:} Lorentz violation; Standard-Model Extension; Casimir--Lifshitz interaction; dispersive dielectrics.\par\normalsize
\vspace{4mm}
\end{@twocolumnfalse}]
\fi

\section{Introduction}\label{sec:intro}
A background that violates Lorentz symmetry modifies the propagation
of electromagnetic fluctuations and their reflection at material
boundaries. The Casimir interaction is sensitive to both processes.
For partially transparent bodies, propagation within the material
introduces an additional length scale, the slab thickness.
The interplay between material dispersion and finite thickness
can enhance or suppress the response of the quantum vacuum to
Lorentz violation. In this work, we establish general constraints
on this response and determine the conditions under which
such an enhancement can occur.

The attraction between ideal conducting plates \cite{Casimir1948} and the
retarded interaction between polarizable atoms \cite{CasimirPolder1948}
connect the macroscopic and microscopic descriptions of dispersion forces.
Lifshitz theory incorporates the frequency-dependent dielectric response
\cite{Lifshitz,DLP1961}. Its weak-susceptibility expansion recovers the
pairwise interaction and provides systematic corrections to that limit
\cite{Milton,Buhmann}. For finite slabs, Green-function and stress-tensor
methods account for dispersion and absorption \cite{Matloob99,Matloob01},
while scattering formulations express the interaction in terms of
reflection amplitudes and propagation factors \cite{Mochan,Rahi,Pirozhenko2008}.
Related treatments of uniaxial media and electromagnetic sheets
\cite{Parashar2012} and of Casimir torque \cite{Broer} furnish useful
checks on the anisotropic scattering problem.

Departures from Lorentz symmetry can be described within the Standard-Model
Extension (SME), where background coefficients couple to operators built
from conventional fields \cite{Colladay1997,Colladay1998}. The constitutive
formulation of its photon sector \cite{KM} is particularly convenient
for systems with interfaces. Casimir configurations have been studied
in Lorentz-violating electrodynamics for conducting boundaries
\cite{FrankTuran} and semi-infinite ponderable media \cite{MR2016}.
In the latter work, the Lorentz-violating coefficients in
the vacuum gap are assumed to be negligible compared with
those in the dielectric media. In contrast, we consider
one homogeneous photon background across the vacuum and both finite slabs.
The background acts on the propagation through the gap as well as the
reflection and propagation within the dielectrics. Other investigations
have addressed electromagnetic propagators and a semitransparent mirror
in the CPT-even sector \cite{Borges2022}, and the vacuum stress between
conducting plates in the CPT-odd Maxwell--Chern--Simons sector
\cite{Kharlanov,MR2017}.

Scalar theories provide complementary examples of how modified propagation
and boundary conditions affect vacuum energies, at zero and finite
temperature \cite{Cruz2017,CruzThermal,Erdas2025}. Green-function approaches
have established the dependence on the orientation of constant vector and
tensor backgrounds \cite{EscobarLocal,EscobarTensor}; semitransparent
mirrors have also been studied in a scalar theory \cite{Linares}.
More recently, an effective-metric formulation has related vacuum energies
in nonlinear scalar and electromagnetic theories to the geometry of their
linearized fluctuations \cite{EscobarMetric2026}. In the present work, a change of integration variables allows
us to absorb the effects of Lorentz violation on vacuum
propagation into the integration measure and an effective
anisotropic description of the dielectric media.
The reflection amplitudes, however, retain their dependence
on material dispersion and slab thickness. To establish
bounds that are independent of these material properties,
we therefore examine how the reflection amplitudes vary
with the Lorentz-violating background.

We fix the intrinsic susceptibilities and physical dimensions in the
conventional matter-sector coordinates. This allows us to isolate the electromagnetic contribution
to the Casimir interaction. The same Lorentz-violating
background can also modify the binding of matter, the optical
properties of the materials, and their equilibrium dimensions.
These effects may contribute to the interaction at the same
order in the background coefficients
\cite{Bailey,Muller2003,Muller}.
For a uniaxial background normal to the slabs, we derive optimal bounds on
the fractional corrections to the interaction energy and pressure, valid
for passive dielectric spectra and unequal thicknesses under the stated
regularity assumptions. We further prove that the magnitude of either
linear correction cannot exceed that for ideal mirrors at the same
separation, even when the fractional response is enhanced.

For identical single-resonance dielectrics we then examine how thickness
redistributes the momentum contributions to the response. The strictly
dilute behavior is monotonic, but higher orders in susceptibility can
reverse this trend; the Green-tensor expansion provides a separate
calculation of the first finite-contrast correction. Rotational covariance
extends the linear result to an arbitrary background orientation.

We begin in Secs.~\ref{sec:model} and \ref{sec:scattering}
by introducing the constitutive model and deriving the scattering
expressions for the interaction energy and pressure.
The bounds on the response coefficients are presented in
Sec.~\ref{sec:bounds}, with their proofs given in
Appendix~\ref{app:bounds}. We then examine the limiting regimes
and the role of slab thickness in Secs.~\ref{sec:limits}
and \ref{sec:numerics}, respectively, before discussing the
angular dependence and the physical implications of the
fixed-material assumption in Sec.~\ref{sec:discussion}.
The weak-contrast expansion and its independent derivation
using the electromagnetic Green tensor are developed in
Appendices~\ref{app:weak} and \ref{app:green}.

\section{Constitutive model}\label{sec:model}
The photon Lagrangian in the CPT-even minimal SME reads, in natural units and with metric signature $(+,-,-,-)$,
\begin{equation}
 \mathcal L=-\tfrac14 F_{\mu\nu}F^{\mu\nu}
 -\tfrac14(k_F)_{\mu\nu\alpha\beta}F^{\mu\nu}F^{\alpha\beta},
\end{equation}
where $F_{\mu\nu}=\partial_\mu A_\nu-\partial_\nu A_\mu$ is the electromagnetic field strength. The dimensionless tensor $k_F$ has the algebraic symmetries of the Riemann tensor and vanishing double trace. We use the constitutive parametrization of Ref.~\cite{KM}, in which $(\kappa_{DE})^{jk}=-2(k_F)^{0j0k}$, $(\kappa_{HB})^{jk}=\epsilon^{jpq}\epsilon^{krs}(k_F)^{pqrs}/2$, and $(\kappa_{DB})^{jk}=(k_F)^{0jpq}\epsilon^{kpq}=-(\kappa_{HE})^{kj}$. Here $\epsilon^{ijk}$ is the three-dimensional Levi-Civita symbol. We restrict attention to
\begin{align}
 \kappa_{DE}&=\K,\qquad \kappa_{HB}=-\K,\nonumber\\
 \kappa_{DB}&=\kappa_{HE}=0,\qquad \Tr\K=0,
\end{align}
where $\K$ is real and symmetric. In the notation of Ref.~\cite{KM},
$\widetilde\kappa_{e-}=(\kappa_{DE}-\kappa_{HB})/2
-\Id\Tr(\kappa_{DE})/3=\K$. The remaining anisotropic coefficients
vanish in this sector, which is nonbirefringent in vacuum at first order.
The isotropic coefficient
$\widetilde\kappa_{\rm tr}
=\frac{1}{3}\operatorname{Tr}(\kappa_{DE})$
is set to zero.

To isolate the effect of a single preferred axis, we first
consider a uniaxial background. Rotational symmetry about its
axis $\bm u$, together with the trace-free condition, fixes
the tensor to the form
\begin{equation}\label{eq:K}
 K_{ij}=\frac{\lambda}{2}(3u_i u_j-\delta_{ij}),
 \qquad |\lambda|\ll 1,\quad |\bm u|=1.
\end{equation}
The normalization makes $\lambda$ the eigenvalue along $\bm u$,
while the two transverse eigenvalues are $-\lambda/2$.
When this axis is normal to the slabs, the background preserves
the rotational symmetry of the planar geometry, and the transverse-electric (TE)
and transverse-magnetic (TM) channels remain decoupled.

\begin{figure}[t]
 \centering
 \includegraphics[width=\columnwidth]{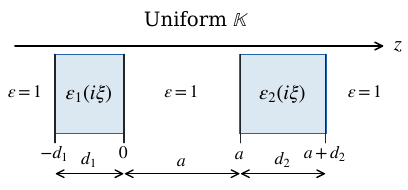}
 \caption{Two dielectric slabs of thicknesses $d_1$ and $d_2$, separated by a vacuum gap $a$. The same photon-sector background $\K$ is present in all five regions.}\label{fig:geometry}
\end{figure}

Two slabs occupy $-d_1<z<0$ and $a<z<a+d_2$, where $a,d_1,d_2>0$. They are infinite in the transverse plane, with common normal $\bm n=\hat{\bm z}$. Vacuum fills the remaining regions, as illustrated in Fig.~\ref{fig:geometry}. The tensor $\K$ is spatially uniform. The normalized electromagnetic fields obey the constitutive laws
\begin{equation}\label{eq:constit}
 \bm D=(\eps\Id+\K)\bm E,\qquad
 \bm H=(\Id-\K)\bm B,
\end{equation}
where $\eps=1$ in vacuum and $\eps=\eps_j(\omega)$ in slab $j$.
The susceptibility $\chi_j=\eps_j-1$ measures the dielectric
contrast of each slab relative to vacuum. The intrinsic material
response is local, isotropic, and nonmagnetic, with $\chi_j$
independent of $\K$. The explicit background terms in
Eq.~\eqref{eq:constit} modify the effective permittivity and
inverse permeability in both the slabs and the vacuum.

Throughout this work, derivatives with respect to $\lambda$ are taken at fixed physical
separation, thicknesses, and intrinsic material parameters.
Length and time are measured in the conventional matter-sector
coordinates. A coordinate change that redistributes
nonbirefringent coefficients between sectors must also transform
the material data \cite{Bailey,Muller}; the response coefficients below
refer to this specified convention.
For a causal, passive dielectric with a real time-domain response
and $\eps(\omega)\to1$ at high frequency, the standard
Kramers--Kronig relation on the imaginary axis,
$\omega=i\xi$ with $\xi>0$, gives \cite{DLP1961}
\begin{equation}\label{eq:spectral}
 \chi(i\xi)=\frac{2}{\pi}\int_0^\infty
 \frac{\omega\operatorname{Im}\eps(\omega)}
      {\omega^2+\xi^2}\,\dd\omega,
\end{equation}
where the spectral density $2\omega\operatorname{Im}\eps(\omega)/\pi$
may more generally be interpreted as a positive measure, including
discrete spectral weights. Passivity then implies $\eps(i\xi)\ge1$ and
$\partial_\xi\eps(i\xi)\le0$. These properties underlie the bounds derived below without selecting a particular dispersion law. We assume finite, differentiable responses for $\xi>0$ and the integrability and domination needed to differentiate the scattering integrals. Singular zero-frequency limits are admitted when these operations remain valid. A nonzero interaction requires both slabs to have nonzero contrast on a common frequency set of positive measure. Additional assumptions needed for the integrated nonretarded limits are stated where those limits are taken.

For the explicit thickness scans we use a lossless oscillator,
\begin{equation}\label{eq:osc}
 \eps_j(i\xi)=1+\frac{\omega_{p,j}^2}{\omega_{0,j}^2+\xi^2},
\end{equation}
with resonance frequency $\omega_{0,j}>0$ and oscillator strength
$\omega_{p,j}^2>0$. Writing $\eps_{s,j}=\eps_j(0)$, the static
susceptibility is
$\chi_{s,j}=\eps_{s,j}-1=\omega_{p,j}^2/\omega_{0,j}^2$.
The susceptibility decays as $\xi^{-2}$ at high frequency.
The analysis is at zero temperature and retains terms through
first order in $\lambda$.

\section{Finite-slab scattering}\label{sec:scattering}
For normal alignment, $\bm u=\bm n=\hat{\bm z}$,
Eq.~\eqref{eq:K} becomes
\[
 \K=
 \begin{pmatrix}
  -\lambda/2 & 0 & 0 \\
  0 & -\lambda/2 & 0 \\
  0 & 0 & \lambda
 \end{pmatrix}.
\]
Substituting this form into Eq.~\eqref{eq:constit} gives the
tangential and normal components of the effective permittivity
and inverse permeability:
\begin{align*}
 e_{t,j}&=\eps_j-\frac{\lambda}{2},
 & e_{z,j}&=\eps_j+\lambda,\\
 \nu_t&=1+\frac{\lambda}{2},
 & \nu_z&=1-\lambda.
\end{align*}
Here $j=0$ denotes vacuum, with $\eps_0=1$. The inverse-permeability
components are common to all regions because the background is
homogeneous and the materials are intrinsically nonmagnetic.

Rotational symmetry in the interface plane allows us to choose
the in-plane wave vector along $x$. For fields proportional to
$\exp(ikx-i\omega t_{\rm lab})$, with $k\ge0$, Maxwell's equations
then decouple into transverse-electric (TE) modes, described by
$E_y$, and transverse-magnetic (TM) modes, described by $H_y$:
\begin{align}
 \partial_z(\nu_t\partial_z E_y)
 +(e_t\omega^2/c^2-\nu_z k^2)E_y&=0,\\
 \partial_z(e_t^{-1}\partial_z H_y)
 +[\omega^2/(c^2\nu_t)-k^2/e_z]H_y&=0.
\end{align}
After continuing to imaginary frequency $\omega=i\xi$, with
$\xi>0$, we write $s=\xi/c$ and seek exponential solutions
in each homogeneous region:
\[
 E_y(z)\propto e^{\pm q_{j,\TE}z},
 \qquad
 H_y(z)\propto e^{\pm q_{j,\TM}z}.
\]
Substitution into the corresponding field equations gives
\begin{align}
 q_{j,\TE}^2
 &=\frac{e_{t,j}}{\nu_t}s^2
   +\frac{\nu_z}{\nu_t}k^2,
 \label{eq:qte}\\
 q_{j,\TM}^2
 &=\frac{e_{t,j}}{\nu_t}s^2
   +\frac{e_{t,j}}{e_{z,j}}k^2.
 \label{eq:qtm}
\end{align}
Here the constitutive coefficients are evaluated at $i\xi$,
and $q_{j,\TE}$ and $q_{j,\TM}$ are chosen as the positive roots.
The field in each finite slab is a linear combination of the
two exponential solutions.
These decay exponents reproduce the standard expressions
for a uniaxial magnetodielectric given in
Eqs.~(27) and (28) of Ref.~\cite{Parashar2012},
under the identifications
$\eps_\perp=e_t$, $\eps_\parallel=e_z$,
$\mu_\perp=\nu_t^{-1}$, and $\mu_\parallel=\nu_z^{-1}$.
The same correspondence reproduces the reduced
interface admittances introduced below.

At a source-free interface, continuity of tangential $\bm E$
and $\bm H$ requires continuity of $E_y$ and $\nu_t E_y'$ in TE,
and of $H_y$ and $H_y'/e_t$ in TM, where a prime denotes
$\partial_z$. For incidence from vacuum onto medium $j$, we
normalize the incident amplitude to unity. The reflected and
transmitted amplitudes, $r$ and $t_{\rm tr}$, refer to $E_y$ in
TE and $H_y$ in TM.

Introducing the reduced admittances
$Y_{j,\TE}=\nu_t q_{j,\TE}$ and
$Y_{j,\TM}=q_{j,\TM}/e_{t,j}$, the continuity conditions become
$1+r=t_{\rm tr}$ and
$Y_{0,\sigma}(1-r)=Y_{j,\sigma}t_{\rm tr}$.
Eliminating $t_{\rm tr}$ gives the interface reflection amplitude
\begin{equation}\label{eq:r}
 r_{j,\sigma}
 =\frac{Y_{0,\sigma}-Y_{j,\sigma}}
        {Y_{0,\sigma}+Y_{j,\sigma}},
 \qquad \sigma=\TE,\TM.
\end{equation}
Since vacuum lies on both sides of each slab, reversing the interface reverses $r$, and the product of the transmission amplitudes is $1-r^2$. Summing internal round trips gives the full reflection amplitude
\begin{equation}\label{eq:R}
 R_{j,\sigma}=\frac{r_{j,\sigma}(1-e^{-2q_{j,\sigma}d_j})}
 {1-r_{j,\sigma}^2e^{-2q_{j,\sigma}d_j}}.
\end{equation}
This expression is exact in thickness. It vanishes for zero contrast or vanishing thickness and approaches the interface amplitude in the half-space limit. At $\lambda=0$, this expression reduces to the
conventional finite-slab reflection amplitude given
in Eq.~(4) of Ref.~\cite{Pirozhenko2008}, up to the
sign convention for the TM polarization.

The scattering determinant for a round trip across the gap is diagonal. Let $X_\sigma=R_{1,\sigma}R_{2,\sigma}\exp(-2q_{0,\sigma}a)$. With isolated-slab self-energies subtracted, the interaction energy per area $\ee=E_C/A$ (where $A$ is the interface area used to define the density) and normal pressure are \cite{Rahi}
\begin{align}
 \ee&=\frac{\hbar}{4\pi^2}\int_0^\infty\!\dd\xi
 \int_0^\infty\!k\dd k\sum_\sigma\ln(1-X_\sigma),\label{eq:energy}\\
 P&=-\frac{\hbar}{2\pi^2}\int_0^\infty\!\dd\xi
 \int_0^\infty\!k\dd k\sum_\sigma q_{0,\sigma}\frac{X_\sigma}{1-X_\sigma}.\label{eq:pressure}
\end{align}
The pressure is $-\partial_a\ee$ at fixed physical thicknesses and material parameters. Consequently, the ratios $d_j/a$ vary when taking this derivative. At $\lambda=0$, Eqs.~\eqref{eq:energy} and \eqref{eq:pressure} reduce to the finite-thickness Lifshitz interaction, with the usual half-space result recovered as $d_j\to\infty$ \cite{Lifshitz,Rahi}. The scattering construction is well defined for the positive Euclidean constitutive tensors obtained at sufficiently small $|\lambda|$.

\subsection{Linear coefficients}
Let $Q_j=\sqrt{k^2+\eps_j s^2}$ and write $q_{j,\sigma}=Q_j+\lambda b_{j,\sigma}+O(\lambda^2)$. Equations~\eqref{eq:qte} and \eqref{eq:qtm} give
\begin{align}
 b_{j,\TE}&=-\frac{(\eps_j+1)s^2+3k^2}{4Q_j},\\
 b_{j,\TM}&=-\frac{(\eps_j+1)s^2+3k^2/\eps_j}{4Q_j}.
\end{align}
The vacuum coefficients agree, $b_0=-(2s^2+3k^2)/(4Q_0)$. In a material they generally differ: $q_{j,\TE}-q_{j,\TM}=-3\lambda k^2(1-1/\eps_j)/(4Q_j)+O(\lambda^2)$. Absence of vacuum birefringence at this order does not imply degenerate decay rates inside a dielectric.

Having obtained the linear corrections to the decay exponents,
we now determine their effect on the reflection amplitudes.
Substituting the expansion
$q_{j,\sigma}=Q_j+\lambda b_{j,\sigma}+O(\lambda^2)$
into the reduced admittances gives
\begin{align*}
 Y_{j,\TE}
 &=\left(1+\frac{\lambda}{2}\right)
   (Q_j+\lambda b_{j,\TE})+O(\lambda^2),\\
 Y_{j,\TM}
 &=\frac{Q_j+\lambda b_{j,\TM}}{\eps_j-\lambda/2}
   +O(\lambda^2).
\end{align*}
Their values in the absence of Lorentz violation are
$Y_{j,\TE}^{(0)}=Q_j$ and
$Y_{j,\TM}^{(0)}=Q_j/\eps_j$. Writing
\[
 Y_{j,\sigma}
 =Y^{(0)}_{j,\sigma}(1+\lambda\eta_{j,\sigma})
 +O(\lambda^2),
\]
the corresponding relative linear corrections are
\begin{align}
 \eta_{j,\TE}&=\frac{b_{j,\TE}}{Q_j}+\frac12,\\
 \eta_{j,\TM}&=\frac{b_{j,\TM}}{Q_j}+\frac{1}{2\eps_j}.
\end{align}
In vacuum, where $\eps_0=1$, both polarizations give
$\eta_{0,\sigma}=-k^2/(4Q_0^2)$.
Superscripts $(0)$ and $(1)$ henceforth denote the constant
and linear Taylor coefficients at $\lambda=0$.

The interface reflection amplitude depends on the background
through the admittances on either side of the interface.
Differentiating Eq.~\eqref{eq:r} with respect to $\lambda$
at fixed $k$ and $\xi$, and evaluating at $\lambda=0$, gives
\[
 r^{(1)}
 =\frac{2Y_0^{(0)}Y_j^{(0)}}
        {(Y_0^{(0)}+Y_j^{(0)})^2}
   (\eta_0-\eta_j).
\]
Using the unperturbed reflection amplitude, this expression
can be written more compactly as
\begin{equation}
 r^{(1)}
 =\frac12[1-(r^{(0)})^2](\eta_0-\eta_j).
\end{equation}

For a slab of finite thickness, the background modifies both
the reflection at its interfaces and the propagation between
them. To separate these contributions, we suppress the indices
$j,\sigma$ and write $r=r^{(0)}$ and $Z=e^{-2Qd}$.
The propagation factor inside the slab expands as
\[
 e^{-2qd}
 =Z(1-2\lambda db)+O(\lambda^2).
\]
The linear correction to the slab reflection amplitude
in Eq.~\eqref{eq:R} therefore follows from the chain rule,
\[
 R^{(1)}
 =\frac{\partial R}{\partial r}r^{(1)}
  -2dbZ\frac{\partial R}{\partial Z},
\]
where the partial derivatives are evaluated at $\lambda=0$.
Explicitly,
\begin{align}
 R^{(1)}={}&
 \frac{(1-Z)(1+r^2Z)}{(1-r^2Z)^2}r^{(1)}
 \nonumber\\
 &+\frac{2dbZr(1-r^2)}{(1-r^2Z)^2}.
 \label{eq:R1}
\end{align}
The first term accounts for the change in the interface
reflection amplitude, whereas the second arises from the
modified propagation within the slab.

The propagation across the vacuum gap introduces a further
contribution. Expanding the round-trip factor
$X=R_1R_2e^{-2q_0a}$ as
$X=X_0+\lambda X_1+O(\lambda^2)$, we obtain
\begin{align}
 X_1={}&e^{-2Q_0a}
 \big[R_1^{(1)}R_2^{(0)}+R_1^{(0)}R_2^{(1)}
 \nonumber\\
 &\hspace{19mm}-2ab_0R_1^{(0)}R_2^{(0)}\big],
\end{align}
where $X_0=X|_{\lambda=0}$ and
$X_1=\partial_\lambda X|_{\lambda=0}$.
The polarization index is implicit.
The first two terms describe the changes in the reflection
amplitudes of the individual slabs, while the last accounts
for the change in propagation across the gap.

We can now expand the interaction energy and pressure.
The logarithmic factor entering Eq.~\eqref{eq:energy} becomes
\[
 \ln(1-X)
 =\ln(1-X_0)-\lambda\frac{X_1}{1-X_0}
 +O(\lambda^2).
\]
Similarly, the pressure kernel in Eq.~\eqref{eq:pressure}
takes the form
\begin{align*}
 \frac{q_0X}{1-X}
 ={}&\frac{Q_0X_0}{1-X_0}\\
 &+\lambda\left[
 \frac{b_0X_0}{1-X_0}
 +\frac{Q_0X_1}{(1-X_0)^2}
 \right]+O(\lambda^2).
\end{align*}
Consequently, the energy and pressure admit the expansions
$\ee=\ee_0+\lambda\ee_1+O(\lambda^2)$ and
$P=P_0+\lambda P_1+O(\lambda^2)$, with
\begin{align}
 \ee_1&=-\frac{\hbar}{4\pi^2}\int\dd\xi\,k\dd k
 \sum_\sigma\frac{X_1}{1-X_0},
 \label{eq:E1}\\
 P_1&=-\frac{\hbar}{2\pi^2}\int\dd\xi\,k\dd k
 \nonumber\\[-2pt]
 &\quad\times\sum_\sigma\left[
 \frac{b_0X_0}{1-X_0}
 +\frac{Q_0X_1}{(1-X_0)^2}
 \right].
 \label{eq:P1}
\end{align}
Unmarked frequency and momentum integrals have limits $0$ to $\infty$. For nonzero conventional attraction define
\begin{equation}\label{eq:G}
 G_E=\ee_1/\ee_0,\qquad G_P=P_1/P_0.
\end{equation}
Thus $\lambda G_E$ and $\lambda G_P$ are the fractional linear corrections. The unexpanded constitutive expressions also provide a direct way to check these derivatives numerically, while the physical conclusions below retain only the linear response.

\section{Bounds on the Casimir--Lifshitz response}\label{sec:bounds}
The background changes both the reflection at each slab and the propagation across the gap. To separate these contributions in Eq.~\eqref{eq:E1}, we absorb the vacuum decay rate into the integration variables. Define
\begin{align}
 S&=\sqrt{1-\lambda}\,s,\qquad k'=\sqrt{1-3\lambda/2}\,k,\\
 q&=\sqrt{S^2+k'^2},\qquad t=S/q,\nonumber\\
 T&=t^2,\qquad U=1-T.
\end{align}
To linear order, $q_{0,\sigma}=q$ for both polarizations.
In terms of the new integration variables $q$ and $t$,
the physical frequency and in-plane wave number are
\[
 \xi=\frac{cqt}{\sqrt{1-\lambda}},
 \qquad
 k=\frac{q\sqrt{1-t^2}}{\sqrt{1-3\lambda/2}}.
\]
The corresponding integration measure becomes
\[
 \dd\xi\,k\dd k
 =\frac{c\,q^2\dd q\,\dd t}
 {\sqrt{1-\lambda}(1-3\lambda/2)}.
\]
Expanding the Jacobian to first order in $\lambda$ gives
\begin{equation}\label{eq:jac}
 \dd\xi\,k\dd k
 =c(1+2\lambda)q^2\dd q\,\dd t+O(\lambda^2).
\end{equation}
To express the propagation and reflection amplitudes in terms
of the transformed variables, we normalize the tangential and
normal permittivities of each medium by their corresponding
vacuum values. To first order in $\lambda$, this gives
\begin{align}
 \bar\eps_{t,j}
 &\equiv\frac{e_{t,j}}{e_{t,0}}
 =1+\chi_j(i\xi)(1+\lambda/2)+O(\lambda^2),\\
 \bar\eps_{z,j}
 &\equiv\frac{e_{z,j}}{e_{z,0}}
 =1+\chi_j(i\xi)(1-\lambda)+O(\lambda^2).
\end{align}
Both normalized permittivities reduce to unity in vacuum.
To first order in $\lambda$, Eqs.~\eqref{eq:qte}--\eqref{eq:r}
then take the standard form for a uniaxial nonmagnetic dielectric
\cite{Parashar2012}. The decay exponents are
\begin{align}
q_{j,\TE}^2&=\bar\eps_{t,j}S^2+k'^2,\\
 q_{j,\TM}^2&=\bar\eps_{t,j}S^2
 +\frac{\bar\eps_{t,j}}{\bar\eps_{z,j}}k'^2,
\end{align}
up to $O(\lambda^2)$. The ratios of admittances agree with those obtained using $Y_0=q$, $Y_{j,\TE}=q_{j,\TE}$ and $Y_{j,\TM}=q_{j,\TM}/\bar\eps_{t,j}$. The energy and pressure are consequently those of the transformed anisotropic scattering problem, multiplied by the measure factor $1+2\lambda$. The susceptibility still depends on the physical frequency $\xi=cqt/\sqrt{1-\lambda}$, so its argument changes when $q,t$ are held fixed. This dependence retains the dispersive response of the original material.

As we show below, for normal alignment, the assumptions of Sec.~\ref{sec:model} imply the strict bounds
\begin{equation}\label{eq:bounds}
 1<G_E<3,\qquad 1<G_P<3,
\end{equation}
provided the interaction is nonzero. These constants are the infimum and supremum over the admissible model class: they are approached by suitable limiting sequences but are not attained at finite nonzero contrast and positive finite separations and thicknesses. The two slabs may have different dielectric spectra and thicknesses.

The proof in Appendix~\ref{app:bounds} begins by establishing
bounds on the linear variation of the reflection magnitude of
each slab. These bounds are then used to constrain the variation
of the round-trip factor $X$ and, consequently, the energy and
pressure kernels $-\ln(1-X)$ and $X/(1-X)$, respectively.
The upper bound is obtained at fixed transformed variables
$q$ and $t$, taking into account both the Jacobian in
Eq.~\eqref{eq:jac} and the frequency dependence of the
susceptibility. For the lower bound, it is more convenient
to keep the physical frequency $\xi$ fixed. In this case,
the lower integration limit in $q$ depends on $\lambda$,
giving rise to a positive boundary contribution that ensures
the strictness of the lower bound.

As a reference, perfectly reflecting mirrors have $X=e^{-2qa}$ for each polarization. Inserting this into Eqs.~\eqref{eq:energy} and \eqref{eq:pressure} gives
\begin{align}
 \ee_{\rm id}&=-\frac{\pi^2\hbar c}{720a^3}
 (1+2\lambda)+O(\lambda^2),\label{eq:Eid}\\
 P_{\rm id}&=-\frac{\pi^2\hbar c}{240a^4}
 (1+2\lambda)+O(\lambda^2).\label{eq:Pid}
\end{align}

At $\lambda=0$, these expressions recover the ideal-conductor result \cite{Casimir1948}. The linear factor can also be checked against the massless constant-tensor scalar result of Ref.~\cite{EscobarTensor}. To this order, the vacuum modes obey $\omega^2/c^2=\beta k_\parallel^2+\alpha k_z^2$, with $\alpha=1+\lambda$ and $\beta=1-\lambda/2$. Identifying $h^{\mu\nu}=\operatorname{diag}(1,-\beta,-\beta,-\alpha)$ in that result gives the factor $\alpha^{3/2}/\beta=1+2\lambda+O(\lambda^2)$. For ideal conducting plates, the TE and TM sectors have Dirichlet and Neumann spectra, respectively, with equal separation-dependent energies; the Neumann zero-mode contribution is independent of $a$. Their sum gives the electromagnetic normalization above.

Both ideal-mirror response coefficients are therefore 2 in this
convention. To compare the magnitude of the linear correction, rather
than its fraction of the dielectric interaction, define
\begin{align}
 f_E&=\frac{\ee_0}{\ee_{\rm id}^{(0)}},&
 S_E&=\frac{\ee_1}{\ee_{\rm id}^{(0)}}=f_E G_E,\label{eq:abs-energy}\\
 f_P&=\frac{P_0}{P_{\rm id}^{(0)}},&
 S_P&=\frac{P_1}{P_{\rm id}^{(0)}}=f_P G_P.\label{eq:absolute-pressure}
\end{align}
Here the superscript $(0)$ denotes the conventional values at the same
separation, given by Eqs.~\eqref{eq:Eid} and \eqref{eq:Pid} at $\lambda=0$.
Because the conventional reflection magnitudes are less than unity,
$0<f_E,f_P<1$ for an admissible nonzero interaction.
The estimate on the round-trip factor also gives an absolute bound,
proved in Appendix~\ref{app:bounds}. Together with Eq.~\eqref{eq:bounds},
it yields
\begin{align}
 f_E&<S_E<\min(3f_E,1+f_E),\nonumber\\
 f_P&<S_P<\min(3f_P,1+f_P).
 \label{eq:absbounds}
\end{align}
In particular, both $S_E$ and $S_P$ lie strictly between
0 and 2. This means that, for a given background and
physical separation, the magnitude of the linear correction
is always smaller than that for ideal mirrors, even when
the relative response coefficients $G_E$ or $G_P$ exceed 2.

The bounds $0$ and $2$ are optimal: the former is approached
as the slab thickness or dielectric contrast tends to zero,
while the latter is recovered in the ideal-reflection limit
discussed in Sec.~\ref{sec:limits}. However, this does not
necessarily imply that the bounds in Eq.~\eqref{eq:absbounds}
are optimal for every fixed value of $f_E$ or $f_P$.
In the following section, we examine the limiting regimes
that establish the optimality of the relative bounds.

\section{Limiting regimes}\label{sec:limits}
The thin-slab expansion depends on both the optical thickness
$q_jd_j$ and the interface reflection amplitude $r_j$.
Expanding Eq.~\eqref{eq:R} in powers of $q_jd_j$ about zero, at fixed frequency, in-plane momentum,
and finite dielectric contrast, gives
\[
 R_j=\frac{2r_jq_jd_j}{1-r_j^2}
 \left[
 1-q_jd_j\frac{1+r_j^2}{1-r_j^2}
 +O((q_jd_j)^2)
 \right].
\]
The leading-order approximation therefore requires
\[
 q_jd_j\frac{1+r_j^2}{1-r_j^2}\ll1.
\]
This condition becomes increasingly restrictive as $|r_j|$
approaches unity, showing that the expansion is not uniform
in the dielectric contrast. Consequently, we take the
thin-slab limit at fixed contrast before considering the
large-contrast limit.

\subsection{Retarded thin slabs}
For finite static permittivities and $a$ much larger than the material resonance wavelengths divided by $2\pi$, the dominant frequencies sample $\eps_j(0)$. In the transformed variables of Sec.~\ref{sec:bounds}, put $u_j=1/\eps_j(0)$ and $\chi_j=\eps_j(0)-1$ in this subsection. Recalling that $T=t^2$ and $U=1-T$, the leading-order
reflection amplitudes in the thin-slab limit are
\begin{align}
 R_{j,\TE}&=-\frac{d_j\chi_j q}{2}T(1+\lambda/2),\\
 R_{j,\TM}&=\frac{d_j\chi_j q}{2}
 [1+u_jU+\lambda(1/2-u_j^2U)].
\end{align}
The first round trip is sufficient at this order in both thicknesses.
The two reflection amplitudes each supply a factor of $q$; together
with the measure in Eq.~\eqref{eq:jac}, this gives the radial integral
$\int_0^\infty q^4e^{-2qa}\dd q=3/(4a^5)$. The result is
\begin{equation}\label{eq:ret}
 \ee_{\rm R}=-\frac{\hbar c d_1d_2}{a^5}(C_0+\lambda C_1),
 \qquad P_{\rm R}=5\ee_{\rm R}/a,
\end{equation}
where the leading coefficients are
\begin{align}
 C_0&=\frac{\chi_1\chi_2}{320\pi^2}
 [18+10(u_1+u_2)+8u_1u_2],\\
 C_1&=\frac{\chi_1\chi_2}{320\pi^2}
 [54+25(u_1+u_2)+16u_1u_2\nonumber\\
 &\hspace{18mm}-10(u_1^2+u_2^2)-8u_1u_2(u_1+u_2)].
\end{align}
The coefficient $C_0$ also follows by expanding the conventional finite-slab amplitudes \cite{Pirozhenko2008} at fixed finite contrast, so the leading retarded thin-slab energy agrees exactly at $\lambda=0$. Since both $\ee_0$ and $\ee_1$ scale as $a^{-5}$ in the
retarded thin-slab limit, the relative energy and pressure
response coefficients coincide. For identical dielectrics with static permittivity $\eps_s$,
the coefficients above give the common value
\begin{equation}\label{eq:GR}
 G_E=G_P\equiv G_{\rm R}=
 \frac{54\eps_s^3+50\eps_s^2-4\eps_s-16}
 {18\eps_s^3+20\eps_s^2+8\eps_s}.
\end{equation}
It increases from $42/23$ to 3 as $\eps_s$ increases from unity to infinity. The monotonicity follows, for $u=1/\eps_s$, from a derivative with numerator $-(180+1008u+1344u^2+640u^3+128u^4)$ and denominator $(18+20u+8u^2)^2$.

The order of limits determines how this upper endpoint is approached. For identical oscillators, the response coefficients in the
full finite-thickness problem depend on three dimensionless
parameters: $D=d/a$, $\Omega=a\omega_0/c$, and $\eps_s$.
Let $G(D,\Omega,\eps_s)$ denote either $G_E$ or $G_P$.
The expression in Eq.~\eqref{eq:GR} was obtained by first
taking the retarded limit and then the thin-slab limit,
at fixed dielectric contrast:
\[
 G_{\rm R}(\eps_s)=
\lim_{D\to0^+}\lim_{\Omega\to\infty}
 G(D,\Omega,\eps_s).
\]
The thin-slab and large-contrast limits, however, do not
commute. In particular,
\begin{align*}
\lim_{\eps_s\to\infty}\lim_{D\to0^+}
\lim_{\Omega\to\infty}G(D,\Omega,\eps_s)&=3,\\
\lim_{D\to0^+}\lim_{\eps_s\to\infty}\lim_{\Omega\to\infty}G(D,\Omega,\eps_s)&=2.
\end{align*}
For any prescribed accuracy in the first sequence, one can choose a finite static contrast, a sufficiently small positive $D$, and then a sufficiently large finite $\Omega$. Every member retains a transparent oscillator spectrum and nonzero interaction. This construction establishes the sharpness of the upper bound in Eq.~\eqref{eq:bounds} within the admissible material class.

In the second sequence, increasing the dielectric contrast
at fixed positive thickness gives $r_{\rm TE}\to-1$,
$r_{\rm TM}\to1$, and $e^{-2q_{j,\sigma}d_j}\to0$
for almost every integration angle. Consequently, the
full slab reflection amplitudes in Eq.~\eqref{eq:R}
approach those of ideal mirrors. As shown in
Appendix~\ref{app:bounds}, the linear reflection
corrections vanish in this limit, leaving only the
contribution from the transformed integration measure.
Equations~\eqref{eq:Eid} and \eqref{eq:Pid} then give
$G_E=G_P=2$, independently of $D$. The thin-slab expansion is therefore not uniform in contrast; a sufficient scale condition at large contrast is $\eps_s d_j/a\ll1$.

\subsection{Nonretarded thin slabs}\label{sec:nonretarded}
The electrostatic approximation removes the exponential
suppression of high-frequency contributions associated with
propagation across the gap. As in the conventional nonretarded
Lifshitz theory \cite{Lifshitz}, the convergence of the resulting
frequency integrals relies on the decay of the dielectric response.
We therefore assume
\begin{equation}\label{eq:nr_integrability}
 \int_0^\infty\chi_1(i\xi)\chi_2(i\xi)\,\dd\xi<\infty,
\end{equation}
together with sufficient regularity and domination to interchange
the electrostatic and thin-slab limits, as well as differentiation
with respect to $\lambda$, with frequency integration.
These conditions are satisfied by the oscillator model in
Eq.~\eqref{eq:osc}, for which $\chi_j(i\xi)=O(\xi^{-2})$ at high
frequencies, but are not guaranteed by passivity and
high-frequency transparency alone.

When the transit time $a/c$ is short compared with the relevant material response times, the leading TM reflection is electrostatic and the TE contribution vanishes. For the oscillator model, a sufficient condition for the electrostatic regime, including large contrast, is $a\omega_0/c\ll1$ and $a\omega_p/c\ll1$. The frequency dependence of the material response is retained. Changing variable from $k$ to $q=k(1-3\lambda/4)$ at fixed $\xi$ gives
\begin{equation}
R_{j,\TM}=\tfrac12d_jq(F_j+\lambda H_j),
\end{equation}
where $F_j=\eps_j-1/\eps_j$ and $H_j=(\eps_j-1)(1/2-1/\eps_j^2)$, with all responses evaluated at $i\xi$. Since $\chi_j\le F_j\le2\chi_j$ and $|H_j|\le\chi_j/2$, Eq.~\eqref{eq:nr_integrability} controls the frequency integrals below. The measure is $k\dd k=(1+3\lambda/2)q\dd q$. Inserting these quantities into the leading round trip gives
\begin{align}
 \ee_{\rm NR}&=-\frac{3\hbar d_1d_2}{128\pi^2a^4}
 (\mathcal J_0+\lambda\mathcal J_1),\qquad
 P_{\rm NR}=4\ee_{\rm NR}/a,\label{eq:NR}\\
 \mathcal J_0&=\int_0^\infty F_1F_2\dd\xi,\\
 \mathcal J_1&=\tfrac32\mathcal J_0+\int_0^\infty
 (H_1F_2+F_1H_2)\dd\xi.
\end{align}
The $\lambda=0$ part of Eq.~\eqref{eq:NR} likewise agrees with the electrostatic thin-slab expansion of the conventional Lifshitz expression \cite{Pirozhenko2008,Rahi}, including the factor $3/(128\pi^2)$ and the full frequency integral. For the identical lossless oscillator of Eq.~\eqref{eq:osc}, set $v=\sqrt{\eps_s}$, $f=v^2-1$, $Q(v)=v^4+v^3+4v^2+v+1$ and $N(v)=5v^6+5v^5+16v^4-2v^3-2v^2-3v-3$. Partial fractions in $\xi^2+\omega_0^2$ and $\xi^2+v^2\omega_0^2$ yield
\begin{align}
 \mathcal J_0&=\frac{\pi\omega_0 f^2Q(v)}{4v^3(v+1)},\\
 \mathcal J_1&=\frac{\pi\omega_0 f^2N(v)}{8v^5(v+1)},
\end{align}
Since both $\ee_0$ and $\ee_1$ scale as $a^{-4}$ in the
nonretarded thin-slab limit, the relative energy and pressure
response coefficients coincide, as in the retarded limit.
Their common value is
\begin{equation}\label{eq:GNR}
 G_E=G_P\equiv G_{\rm NR}
 =\frac{\mathcal J_1}{\mathcal J_0}
 =\frac{N(v)}{2v^2Q(v)}.
\end{equation}
The elementary integral underlying this reduction is $\int_0^\infty[(\xi^2+A^2)(\xi^2+B^2)]^{-1}\dd\xi=\pi/[2AB(A+B)]$, with its derivative in $B$ for squared denominators. The derivative of Eq.~\eqref{eq:GNR} in $v$ has positive denominator $2v^3Q^2$ and numerator $8v^8+25v^7+42v^6+60v^5+78v^4+51v^3+54v^2+12v+6$. The common response coefficient $G_{\rm NR}$ increases
monotonically from 1 to $5/2$ as $\eps_s$ increases. Taking the nonretarded limit first, then the thin-slab limit at finite contrast, and finally $\eps_s\to1^+$ gives
\[
 \lim_{\eps_s\to1^+}\lim_{D\to0^+}\lim_{\Omega\to0^+}G=1.
\]
As for the upper endpoint, a sequence with finite parameters approaches this value and establishes sharpness of the lower bound in Eq.~\eqref{eq:bounds}. The ratios at zero contrast are understood only as limits, since the energy itself vanishes.
\begin{figure}[t]
 \centering
 \includegraphics[width=\columnwidth]{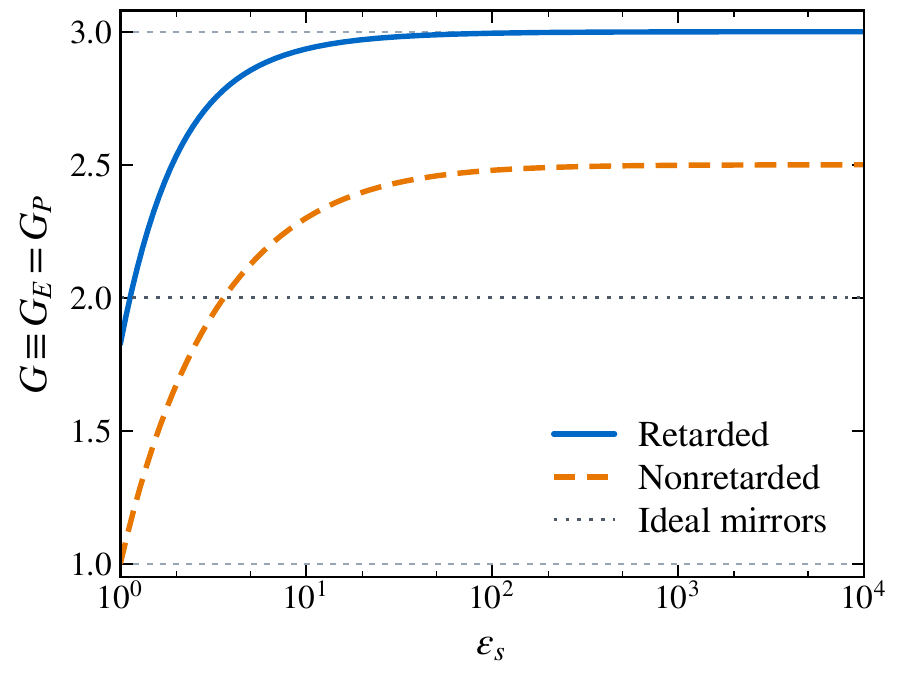}
 \caption{Common energy and pressure response coefficient $G\equiv G_E=G_P$ for identical thin slabs in the retarded and nonretarded limits, as a function of the static permittivity. The nonretarded curve uses a lossless single oscillator. The horizontal line at $G=2$ corresponds to ideal mirrors. Thickness is taken to zero at finite contrast before the contrast is increased; the values at $\eps_s=1$ are dilute limits.}\label{fig:asym}
\end{figure}
Figure~\ref{fig:asym} compares the retarded and nonretarded
thin-slab response coefficients with the ideal-mirror value.
For identical dielectrics, $G_{\rm NR}$ can be expressed as
the weighted average
\[
 G_{\rm NR}=
 \frac{\int_0^\infty F^2 g_{\rm nr}(u)\,\dd\xi}
      {\int_0^\infty F^2\,\dd\xi},
\]
where $u=1/\eps(i\xi)$ and
\[
 g_{\rm nr}(u)=\frac32+\frac{1-2u^2}{1+u}.
\]
Since $g_{\rm nr}(u)$ decreases with $u$ and
$u\ge u_s=1/\eps_s$, we have
$G_{\rm NR}\le g_{\rm nr}(u_s)$.
Furthermore, expressing Eq.~\eqref{eq:GR} in terms of $u_s$
gives
\[
 G_{\rm R}-g_{\rm nr}(u_s)
 =\frac{(u_s+3)(8u_s^2+8u_s+3)}
 {2(u_s+1)(4u_s^2+10u_s+9)}>0.
\]
Thus $G_{\rm R}>G_{\rm NR}$. This inequality compares
the two limiting regimes but does not establish monotonicity
through the retardation crossover.

\subsection{Half-spaces and dilute checks}

In the half-space limit $d_j\to\infty$,
Eq.~\eqref{eq:R} reduces to the single-interface reflection
amplitude $R_{j,\sigma}\to r_{j,\sigma}$. We introduce
the product $\rho_\sigma=r_{1,\sigma}r_{2,\sigma}$
and examine the retarded and nonretarded regimes separately.

In the retarded regime, for finite static permittivities,
the dielectric functions can be replaced by their static
values. Consequently, in the transformed variables,
$\rho_\sigma$ depends on $t$ and $\lambda$, but not on
the radial variable $q$. Using Eqs.~\eqref{eq:energy}
and \eqref{eq:jac}, the interaction energy becomes
\[
\begin{aligned}
 \ee_{\infty,\rm R}
 &=
 \frac{\hbar c(1+2\lambda)}{4\pi^2}
 \sum_\sigma\int_0^1\dd t\\
 &\quad\times
 \int_0^\infty q^2\dd q\,
 \ln(1-\rho_\sigma e^{-2qa}).
\end{aligned}
\]
Expanding the logarithm in powers of
$\rho_\sigma e^{-2qa}$ and integrating term by term gives
\[
 \int_0^\infty q^2\ln(1-\rho_\sigma e^{-2qa})\,\dd q
 =-\frac{1}{4a^3}
 \sum_{n=1}^\infty\frac{\rho_\sigma^n}{n^4}.
\]
In terms of the polylogarithm
$\Li_n(z)=\sum_{\ell=1}^\infty z^\ell/\ell^n$,
the energy is therefore
\begin{equation}
 \ee_{\infty,\rm R}
 =-\frac{\hbar c(1+2\lambda)}{16\pi^2a^3}
 \sum_\sigma\int_0^1\Li_4(\rho_\sigma)\dd t,
\end{equation}
where all contributions are retained through first order
in $\lambda$.

Since both the conventional energy and its linear
correction scale as $a^{-3}$, the relative energy and
pressure response coefficients coincide. For identical
half-spaces, let $m=\sqrt{1+(\eps_s-1)T}$, so that
the products of the interface reflection amplitudes
at $\lambda=0$ are
\[
 \rho_{\TE}^{(0)}
 =\left(\frac{m-1}{m+1}\right)^2,
 \qquad
 \rho_{\TM}^{(0)}
 =\left(\frac{\eps_s-m}{\eps_s+m}\right)^2.
\]
Using the identity $\Li_n'(z)=\Li_{n-1}(z)/z$,
we obtain the common response coefficient
\begin{equation}
 G_E=G_P\equiv G_{\infty,\rm R}
 =2+
 \frac{\displaystyle\sum_\sigma\int_0^1
 \Li_3(\rho_\sigma^{(0)})c_\sigma\,\dd t}
 {\displaystyle\sum_\sigma\int_0^1
 \Li_4(\rho_\sigma^{(0)})\,\dd t},
 \label{eq:GinfR}
\end{equation}
where
\[
 c_\sigma=
 \left.\frac{1}{\rho_\sigma}
 \frac{\partial\rho_\sigma}{\partial\lambda}
 \right|_{\lambda=0}
\]
is the relative linear correction to the product of
the interface reflection amplitudes at fixed transformed
variables. Explicitly,
\[
 c_{\TE}=\frac{1}{m},\qquad
 c_{\TM}=\frac{(\eps_s+1)T-1}
 {m(\eps_s+1-T)}.
\]
The TE expression at $T=0$ is understood by continuity.
The retarded response can exceed the
ideal-mirror value even in the half-space geometry.
For instance, $G_{\infty,\rm R}\simeq2.090$ at
$\eps_s=5$, while $G_{\infty,\rm R}\to2$ as
$\eps_s\to\infty$.

In the nonretarded regime,
the frequency dependence of the dielectric response
must be retained. As discussed in
Sec.~\ref{sec:nonretarded}, the TE contribution vanishes
in the electrostatic limit, while the TM reflection
amplitude becomes
\[
 r_{j,\TM}=\frac{\eps_j-1}{\eps_j+1+\lambda/2}
 +O(\lambda^2),
\]
with $\eps_j$ evaluated at $i\xi$. Thus,
$\rho_{\TM}$ depends on $\xi$ and $\lambda$, but not
on the transverse momentum. Using
$q=k(1-3\lambda/4)$ at fixed $\xi$, the integration
measure becomes $k\dd k=(1+3\lambda/2)q\dd q$
to first order in $\lambda$.
The radial integration can again be performed by expanding
the logarithm. Under the integrability and domination
assumptions of Sec.~\ref{sec:nonretarded}, this yields
\begin{equation}
 \ee_{\infty,\rm NR}
 =-\frac{\hbar(1+3\lambda/2)}{16\pi^2a^2}
 \int_0^\infty\Li_3(\rho_{\TM})\dd\xi.
\end{equation}
Here both energy coefficients scale as $a^{-2}$, so
the relative energy and pressure responses again coincide.
For identical half-spaces, putting
$\rho=[(\eps-1)/(\eps+1)]^2$ at $\lambda=0$,
we obtain
\begin{equation}\label{eq:GinfNR}
\begin{aligned}
 G_E=G_P&\equiv G_{\infty,\rm NR}\\
 &=\frac32-
 \frac{\displaystyle\int_0^\infty
 \Li_2(\rho)/(\eps+1)\dd\xi}
 {\displaystyle\int_0^\infty
 \Li_3(\rho)\dd\xi}
 <\frac32.
\end{aligned}
\end{equation}
Thus, whereas the retarded half-space response can
exceed the ideal-mirror value, the nonretarded response
remains below it.

In contrast to the half-space results, the thin-slab
energies in Eqs.~\eqref{eq:NR} and \eqref{eq:ret}
scale as $d_1d_2/a^4$ and $d_1d_2/a^5$, respectively.
At fixed physical thicknesses, the corresponding
pressures scale as $a^{-5}$ and $a^{-6}$.
At leading order in the thin-slab limit, the decay in each regime
is therefore faster by two inverse powers of separation than for
half-spaces.

An additional check is obtained by expanding the interaction
energy in the intrinsic susceptibilities while retaining
arbitrary slab thicknesses. Since
$r_{j,\sigma}=O(\chi_j)$, Eq.~\eqref{eq:R} reduces to
\[
 R_{j,\sigma}
 =r_{j,\sigma}(1-e^{-2qd_j})+O(\chi_j^2)
\]
in the transformed variables. The leading contribution
to the interaction energy therefore contains the
geometric factor
$e^{-2qa}(1-e^{-2qd_1})(1-e^{-2qd_2})$.
The radial integration can be performed using
\[
\begin{aligned}
 &\int_0^\infty q^{n-1}e^{-2qa}
 (1-e^{-2qd_1})(1-e^{-2qd_2})\,\dd q\\
 &\qquad=\frac{\Gamma(n)}{2^n}\Phi_n,
\end{aligned}
\]
where
\begin{align*}
 \Phi_n={}&a^{-n}-(a+d_1)^{-n}-(a+d_2)^{-n}\\
 &+(a+d_1+d_2)^{-n}.
\end{align*}
The indices $n=2$ and $n=3$ correspond to the nonretarded
and retarded regimes, respectively. In particular,
the geometric factor $\Phi_3$ coincides with that obtained
by pairwise summation of Casimir--Polder interactions
between finite dielectric slabs \cite{Bitbol2013}.

To leading order in both susceptibilities, and subject to
Eq.~\eqref{eq:nr_integrability} in the nonretarded case,
we obtain
\begin{align}
 \ee^{[2]}_{\rm NR}
 &=-\frac{\hbar(1+\lambda)}{64\pi^2}\Phi_2
 \int_0^\infty\chi_1(i\xi)\chi_2(i\xi)\dd\xi,\\
 \ee^{[2]}_{\rm R}
 &=-\frac{23\hbar c}{1920\pi^2}\Phi_3
 \chi_1(0)\chi_2(0)(1+42\lambda/23).
\end{align}
Here square-bracket superscripts denote total degree
in susceptibility. These expressions follow from the
first round trip with the leading linear-in-$\chi_j$
reflection amplitudes, or from the quadratic Green
trace in Appendix~\ref{app:green}.

At $\lambda=0$, volume integration of the retarded
$r^{-7}$ weak-coupling kernel
\cite{CasimirPolder1948,Milton} and the nonretarded
$r^{-6}$ London kernel \cite{Buhmann} reproduces both
numerical prefactors and their respective geometric
factors. The thin-slab results are recovered using
$\Phi_n\sim n(n+1)d_1d_2/a^{n+2}$, while the half-space
limit gives $\Phi_n\to a^{-n}$. These agreements concern
the conventional interaction; the linear corrections
in $\lambda$ follow from the constitutive calculation.

We emphasize that, in the strictly dilute limit,
the common energy and pressure response coefficients
take the values $1$ and $42/23$ in the nonretarded and
retarded regimes, respectively, independently of the
slab thicknesses. As we show in the next section,
this independence is lost at finite retardation.

\section{Thickness dependence}\label{sec:numerics}
The limiting regimes do not determine the behavior between thin films and half-spaces. We consider identical slabs with $d_1=d_2=d$, resonance frequency $\omega_0$, and static susceptibility $\chi_s=\eps_s-1$. We use the dimensionless thickness $D=d/a$ and retardation parameter $\Omega=a\omega_0/c$ introduced in Sec.~\ref{sec:limits}; the dispersion of Eq.~\eqref{eq:osc} is then $\eps(i\xi)=1+\chi_s/[1+(\xi/\omega_0)^2]$.
Varying $D$ at fixed $\Omega,\eps_s$ changes the physical thickness at fixed separation and material response. A separation scan at fixed $d,\omega_0$ instead keeps $D\Omega$ constant.

\subsection{Numerical survey}

The analytical results establish bounds on the relative
response coefficients and describe their behavior in several
limiting regimes. We now examine how the response evolves
between these regimes by numerically evaluating
Eqs.~\eqref{eq:energy}, \eqref{eq:pressure},
\eqref{eq:E1}, and \eqref{eq:P1} for identical slabs
of finite thickness. The resulting coefficients
$G_E=\ee_1/\ee_0$ and $G_P=P_1/P_0$ depend on the thickness
$D$, the retardation parameter $\Omega$, and the static
permittivity $\eps_s$.

\begin{figure*}[t]
 \centering
 \includegraphics[width=0.90\textwidth]{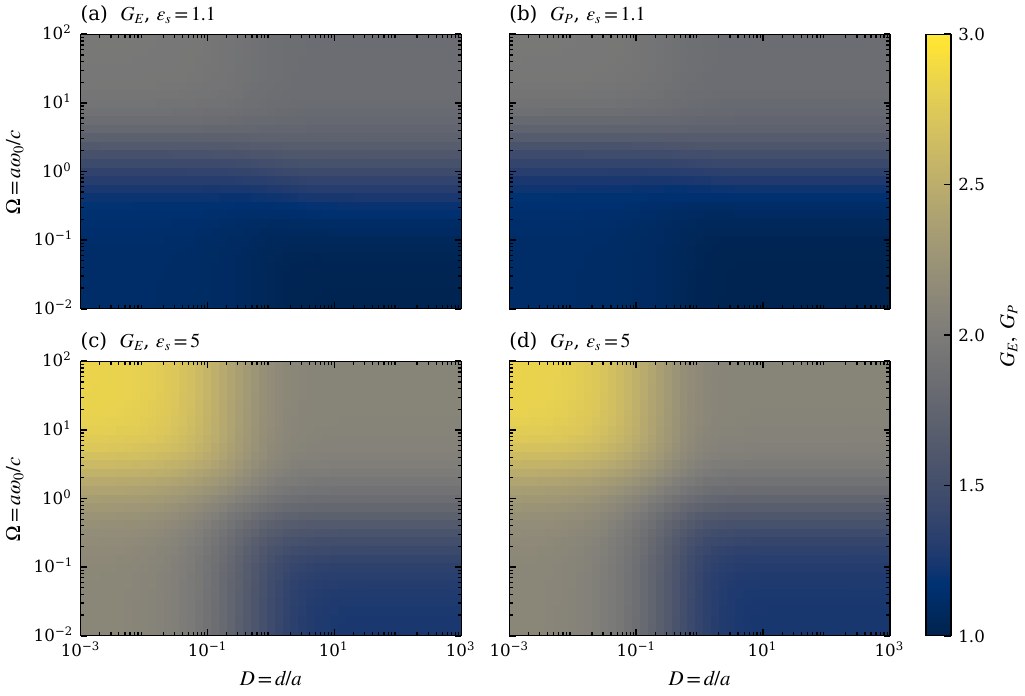}
 \caption{Energy and pressure response coefficients for identical
 single-oscillator slabs as functions of thickness $D$ and retardation
 $\Omega$: (a), (b) $\eps_s=1.1$; (c), (d) $\eps_s=5$.
 All panels share the same color scale, and each cell represents
 one sampled configuration.}
 \label{fig:maps}
\end{figure*}

We explore the parameter ranges $10^{-3}\le D\le10^3$ and
$10^{-2}\le\Omega\le10^2$ using logarithmic increments
$\Delta\log_{10}D=\Delta\log_{10}\Omega=0.125$,
and consider 24 static permittivities in the interval
$1.1\le\eps_s\le100$. The static permittivities comprise 17 logarithmically spaced values
between 1.1 and 100, together with $1.5,2,3,5,10,20,$ and $50$. The sampled
response coefficients span
approximately the intervals $1.0194\le G_E\le2.9485$ and
$1.0181\le G_P\le2.9431$, in agreement with the analytical
bounds $1<G_E,G_P<3$. Figure~\ref{fig:maps} presents
representative results for two dielectric contrasts.

The thickness dependence can be nonmonotonic. At weak dielectric
contrast and small $\Omega$, the response can decrease initially and
then increase, producing an intermediate minimum. At larger $\Omega$,
a shallow maximum can also appear. Thus, increasing the slab thickness
can either enhance or reduce the relative sensitivity, depending on
retardation and dielectric contrast. At fixed $D$ and $\eps_s$, both
sensitivities increase with $\Omega$ throughout the sampled grid.
This last trend is a numerical observation within the explored domain.
\subsection{Dilute limit and nonmonotonic thickness dependence}

The numerical results reveal that increasing the slab thickness
does not necessarily enhance the relative response to Lorentz
violation. To understand the origin of this behavior, we first
examine the dilute limit and then determine how the response
changes as the dielectric contrast increases. An expansion in
the static susceptibility $\chi_s=\eps_s-1$ allows us to
distinguish these two contributions.

We return to the transformed variables introduced in
Sec.~\ref{sec:bounds} and write $p=aq$. For identical
single-resonance dielectrics, the susceptibility evaluated
at the physical frequency
$\xi=cpt/(a\sqrt{1-\lambda})$ becomes
\[
 \chi(i\xi)
 =\frac{\chi_s}{1+(pt/\Omega)^2/(1-\lambda)}.
\]
Introducing the function
\[
 h=\frac{1}{1+(pt/\Omega)^2},
\]
and expanding at fixed $p$ and $t$, we obtain
\[
 \chi(i\xi)=\chi_s h[1-\lambda(1-h)]
 +O(\lambda^2\chi_s).
\]
The term proportional to $\lambda$ accounts for the shift
of the physical frequency associated with the transformation
of the integration variables.

Since the reflection amplitude of each slab is proportional
to $\chi_s$ in the dilute limit, the interaction energy
starts at order $\chi_s^2$. To determine the first correction
to this limit, we expand the slab reflection amplitudes
through quadratic order in $\chi_s$, retaining their
contributions to the interaction energy through cubic order.
The resulting expansion is
\begin{align}
 -\frac{a^3\ee}{\hbar c\chi_s^2}
 &=F_0+\lambda F_1+\chi_s(F_2+\lambda F_3)
 \nonumber\\
 &\quad+O(\chi_s^2,\lambda^2),
 \label{eq:weak}
\end{align}
where the dimensionless functions $F_i$ depend on $D$ and
$\Omega$. The coefficients $F_0$ and $F_2$ describe the
conventional interaction, while $F_1$ and $F_3$ contain the
corresponding linear corrections due to Lorentz violation.
Their explicit integral representations are given in
Appendix~\ref{app:weak} and are independently recovered
from the Green-tensor formulation in Appendix~\ref{app:green}.

Forming the ratio $\ee_1/\ee_0$ and consistently expanding
through first order in $\chi_s$ gives
\begin{align}
 G_E&=G_0+\chi_s G_1+O(\chi_s^2),
 \label{eq:Gweak}\\
 G_0&=\frac{F_1}{F_0},\nonumber\\
 G_1&=\frac{F_3}{F_0}-\frac{F_1F_2}{F_0^2}.
\end{align}
Thus, $G_0$ is the relative energy response in the strictly
dilute limit, whereas $\chi_s G_1$ describes its leading
modification due to finite dielectric contrast.
The expansion is performed at fixed positive $D$ and
$\Omega$; its accuracy need not be uniform over the entire
parameter space.

For identical lossless oscillators, the dilute limit exhibits
a particularly simple behavior. As demonstrated in
Appendix~\ref{app:weak}, the strictly dilute limits of both
$G_E$ and $G_P$ increase monotonically with $D$ and satisfy
the bounds
\[
 1<\lim_{\chi_s\to0^+}G_E<\frac{42}{23},
 \qquad
 1<\lim_{\chi_s\to0^+}G_P<\frac{42}{23},
\]
for finite positive $D$ and $\Omega$.

This monotonic behavior can be understood from the momentum
dependence of the interaction. At leading order in the
susceptibility, the product of the slab reflection amplitudes
contains the thickness-dependent factor
$(1-e^{-2pD})^2$. For thin slabs, this factor behaves as
$4p^2D^2$, giving greater relative weight to large momenta.
As the thickness increases, the factor saturates and
the relative contribution from large momenta decreases.
At fixed $\Omega$, larger values of $p$ sample a less
retarded angular spectrum, for which the relative response
is smaller. Increasing the thickness therefore enhances
the response in the strictly dilute limit.

The situation changes when the dielectric contrast is finite.
The correction $\chi_s G_1$ in Eq.~\eqref{eq:Gweak} introduces
an additional thickness dependence that can oppose the
monotonic increase of $G_0$. Within this approximation,
a stationary point of the energy response satisfies
\[
 \partial_D G_0+\chi_s\partial_D G_1=0.
\]
The appearance of extrema can thus be understood as a
competition between the thickness dependence already present
in the dilute limit and the corrections arising at finite
dielectric contrast.

\begin{figure*}[t]
 \centering
 \includegraphics[width=\textwidth]{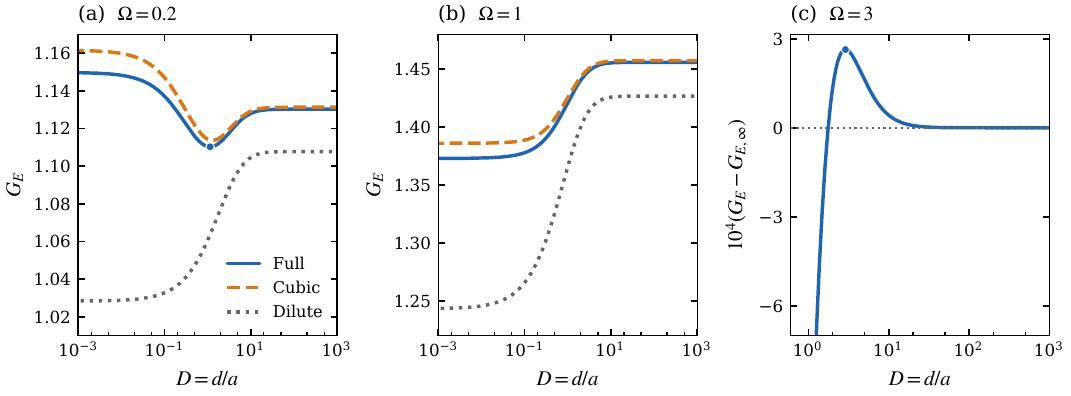}
 \caption{Thickness dependence of the relative energy response
 at $\chi_s=0.1$. Panels (a) and (b) compare the full scattering
 result with the strictly dilute limit and the consistently
 expanded cubic-energy approximation at $\Omega=0.2$ and 1,
 respectively. Panel (c) resolves the shallow maximum of the
 full response at $\Omega=3$ relative to the half-space value,
 $G_{E,\infty}\simeq1.71295783$, obtained with
 $R_\sigma=r_\sigma$. Markers indicate stationary points
 located from $\partial_DG_E=0$. The vertical scales differ
 between panels.}
 \label{fig:extrema}
\end{figure*}

Figure~\ref{fig:extrema} illustrates this competition for
$\chi_s=0.1$. The dilute response increases monotonically
with thickness, whereas the full result can exhibit a
different behavior. At small $\Omega$, the finite-contrast
correction can produce an initial decrease followed by
an increase, giving rise to an intermediate minimum.
At larger $\Omega$, a shallow maximum can also occur.
The cubic-energy approximation provides insight into the
origin of these deviations from the dilute behavior.

\begin{table}[b]
 \caption{Selected stationary points of $G_E$ at $\chi_s=0.1$,
 obtained from the full scattering calculation. The last
 two columns give the corresponding results of the
 consistently expanded cubic-energy approximation.}
 \label{tab:extrema}
 \centering\small\setlength{\tabcolsep}{3pt}
 \begin{tabular}{rcrrrr}\toprule
 $\Omega$&Type&$D$&$G_E$&$D_{\rm cub}$&$G_{\rm cub}$\\
 \midrule
 0.05&min&6.336&1.035889&6.914&1.037123\\
 0.2&min&1.140&1.110269&1.297&1.113721\\
 0.5&min&0.194&1.229131&0.273&1.237536\\
 3&max&2.885&1.713221&1.284&1.716187\\\bottomrule
 \end{tabular}
 
\end{table}

The positions and values of selected stationary points are
reported in Table~\ref{tab:extrema}. Their existence in the
full scattering calculation was verified by locating the
zeros of $\partial_DG_E$ and checking the change of sign
of the derivative across each point. As $\Omega$ increases
from $0.05$ to $0.5$, the reported minima move towards
smaller thicknesses.

Although the cubic-energy approximation accounts for the
competition responsible for nonmonotonic behavior, its
quantitative accuracy becomes important when resolving
particularly shallow extrema. For example, at $\Omega=3$,
the full response exhibits a maximum at $D\simeq2.885$,
whose value exceeds the half-space response by only
$2.63487\times10^{-4}$. At the same thickness, the cubic
approximation differs from the full result by
$2.28519\times10^{-3}$, approximately 8.7 times the
height of the maximum. The perturbative expansion therefore
provides a physical interpretation of the competing
contributions, while the existence and location of this
shallow maximum are established by the full scattering
calculation. These results establish the reported stationary
points without implying their global uniqueness.

\subsection{Endpoint slopes}

The existence of intermediate extrema can be further understood
by examining how the relative energy response changes near the
thin-slab and half-space limits. If the thickness derivative
has opposite signs in these two regimes, the response must
exhibit at least one intermediate extremum. We therefore
determine the leading thickness dependence of $G_E$ near
both limits, keeping the dielectric contrast and retardation
parameter $\Omega$ fixed.

For identical slabs, it is convenient to introduce the
dimensionless interaction energy
\[
 \mathcal F=-\frac{a^3\ee}{\hbar c}
 =\mathcal F_0+\lambda\mathcal F_1+O(\lambda^2),
\]
so that $G_E=\mathcal F_1/\mathcal F_0$.
We first consider the thin-slab limit at fixed finite
dielectric contrast and $\Omega>0$. Since the reflection
amplitude of each slab is proportional to its thickness,
the interaction energy starts at order $D^2$. Determining
the initial slope of $G_E$ requires retaining the next
order in the thickness expansion.

In the physical integration variables $p=aQ_0$ and
$t_0=s/Q_0$, the optical thickness of a slab is
$q_{j,\sigma}d=pmD$, where $m=q_{j,\sigma}/Q_0$.
Expanding the reflection amplitude in Eq.~\eqref{eq:R}
through quadratic order in $D$ gives
\[
 R=DL_*(1-DH_*)+O(D^3),
\]
where the polarization index is implicit and
\begin{equation}\label{eq:thin-amplitude-coeffs}
 L_*=\frac{2pmr}{1-r^2},\qquad
 H_*=\frac{pm(1+r^2)}{1-r^2}.
\end{equation}
The coefficient $L_*$ determines the leading reflection
of a thin slab, whereas $H_*$ accounts for its first
finite-thickness correction.

Substituting this expansion into the interaction energy
and retaining terms through order $D^3$ yields
\[
 \mathcal F
 =D^2\left(\mathcal U+D\mathcal V+O(D^2)\right),
\]
with
\begin{align*}
 \mathcal U&=\frac{1}{4\pi^2}
 \sum_\sigma\int_0^\infty p^2\dd p\int_0^1\dd t_0\,
 e^{-2a q_{0,\sigma}}L_*^2,\\
 \mathcal V&=-\frac{1}{2\pi^2}
 \sum_\sigma\int_0^\infty p^2\dd p\int_0^1\dd t_0\,
 e^{-2a q_{0,\sigma}}L_*^2H_*.
\end{align*}
Both quantities depend on $\lambda$ through the reflection
and propagation coefficients. Writing their constant and
linear Taylor coefficients as $\mathcal U_i$ and
$\mathcal V_i$, respectively, the relative energy response
takes the form
\[
 G_E(D)=
 \frac{\mathcal U_1+D\mathcal V_1+O(D^2)}
      {\mathcal U_0+D\mathcal V_0+O(D^2)}.
\]
Although the interaction energy vanishes as $D\to0^+$,
its relative response approaches the finite value
$G_E(0^+)=\mathcal U_1/\mathcal U_0$. Expanding the ratio
to first order in $D$ gives the initial thickness slope
\begin{equation}\label{eq:thin-slope}
 S_0=\lim_{D\to0^+}\partial_DG_E
 =\frac{\mathcal V_1-G_E(0^+)\mathcal V_0}
        {\mathcal U_0}.
\end{equation}
The sign of $S_0$ determines whether adding material to
a sufficiently thin slab initially enhances or reduces
the relative energy response.

We now consider the opposite limit, $D\to\infty$.
As the thickness increases, the slab reflection amplitudes
approach those of the corresponding semi-infinite media.
To determine how this limit is approached, we return to
the transformed variables of Sec.~\ref{sec:bounds}, with
$p=aq$. The difference between the finite-slab and
half-space energies originates from propagation through
the slabs and is therefore suppressed by factors of the
form $\exp(-2pDm_\sigma)$, where
$m_\sigma=q_{j,\sigma}/q$.

For large $D$, the dominant contribution to this difference
comes from momenta of order $p\sim D^{-1}$. Introducing
the scaled variable $x=pD$, we find that the physical
frequency tends to zero at fixed $x$ and $t$. The leading
correction to the half-space energy is consequently
determined by the static dielectric response.

Let $R_\sigma(x,t)$ denote the slab reflection amplitude
evaluated with the static permittivity and internal
propagation factor $\exp(-2xm_\sigma)$, and let
$r_\sigma(t)$ be the corresponding single-interface
reflection amplitude. The coefficient governing the
approach to the half-space energy is
\begin{align}
 \mathcal B
 &=\frac{1+2\lambda}{4\pi^2}
 \sum_\sigma\int_0^\infty x^2\dd x\nonumber\\
 &\quad\times\int_0^1\dd t\,
 \ln\frac{1-R_\sigma^2(x,t)}{1-r_\sigma^2(t)},
 \label{eq:thick-deficit}\\
 \mathcal F(D)
 &=\mathcal F_\infty-\mathcal B D^{-3}
 +o(D^{-3}).
 \label{eq:thick-expansion}
\end{align}
Here $\mathcal F_\infty$ is the dimensionless half-space
energy, and all expressions are retained through first
order in $\lambda$.

Writing $\mathcal B=\mathcal B_0+\lambda\mathcal B_1
+O(\lambda^2)$ and expanding the ratio
$\mathcal F_1/\mathcal F_0$, we obtain
\[
 G_E(D)=G_{E,\infty}
 +\frac{G_{E,\infty}\mathcal B_0-\mathcal B_1}
        {\mathcal F_{\infty,0}}D^{-3}
 +o(D^{-3}),
\]
where
$G_{E,\infty}=\mathcal F_{\infty,1}/\mathcal F_{\infty,0}$.
Thus the leading deviation from the half-space response
decays as $D^{-3}$.

The corresponding thickness derivative can be obtained
directly from the differentiated energy integral. Under
the rescaling $x=pD$, its limiting integrand contains
\[
 -x^3\partial_x
 \ln\frac{1-R_\sigma^2(x,t)}{1-r_\sigma^2(t)}.
\]
Integration by parts gives
\[
 \begin{split}
 &-\int_0^\infty x^3\partial_x
 \ln\frac{1-R_\sigma^2(x,t)}{1-r_\sigma^2(t)}\,\dd x\\
 &\qquad=3\int_0^\infty x^2
 \ln\frac{1-R_\sigma^2(x,t)}{1-r_\sigma^2(t)}\,\dd x.
 \end{split}
\]
The boundary terms vanish because the logarithm is bounded
at $x=0$ and decays exponentially at large $x$ for fixed
finite static contrast. The same domination applies to
the linear coefficient in $\lambda$. Combining the
constant and linear contributions then gives the scaled
asymptotic slope
\begin{equation}\label{eq:thick-slope}
 S_\infty=\lim_{D\to\infty}D^4\partial_D G_E
 =\frac{3(\mathcal B_1-G_{E,\infty}\mathcal B_0)}
        {\mathcal F_{\infty,0}}.
\end{equation}
Unlike the initial slope $S_0$, the large-thickness
derivative vanishes as the half-space limit is approached.
The scaled quantity $S_\infty$ determines its leading
sign and magnitude.

Equations~\eqref{eq:thin-slope} and \eqref{eq:thick-slope}
provide a criterion for the existence of intermediate
extrema. If $S_0<0$ and $S_\infty>0$, the response must
exhibit at least one minimum. Conversely, if $S_0>0$
and $S_\infty<0$, at least one maximum must occur.
Equal signs do not exclude the existence of extrema.

For $\chi_s=0.1$, the numerical evaluation of the
two slopes gives
\begin{align*}
 (S_0,S_\infty)&=(-0.154983,\,15.268389),
 &&\Omega=0.2,\\
 (S_0,S_\infty)&=(0.046287,\,-0.263628),
 &&\Omega=3.
\end{align*}
These results independently establish the existence of
an intermediate minimum and maximum, respectively,
consistent with the full scattering results in
Fig.~\ref{fig:extrema}.

For the same dielectric contrast, $\chi_s=0.1$,
the dependence of the endpoint slopes on $\Omega$
reveals changes in the thickness dependence of $G_E$.
Numerically, $S_0$ vanishes near $\Omega=0.747741$
and $3.908400$, while $S_\infty$ vanishes near
$\Omega=2.396094$. These values, obtained by bracketed
root searches, mark changes in the sign of the thickness
derivative near the thin-slab and half-space limits,
respectively.
They do not, however, establish the global uniqueness
of the roots or of the intermediate stationary points.

\subsection{Absolute and relative pressure response}
\begin{figure*}[t]
 \centering
 \includegraphics[width=0.92\textwidth]{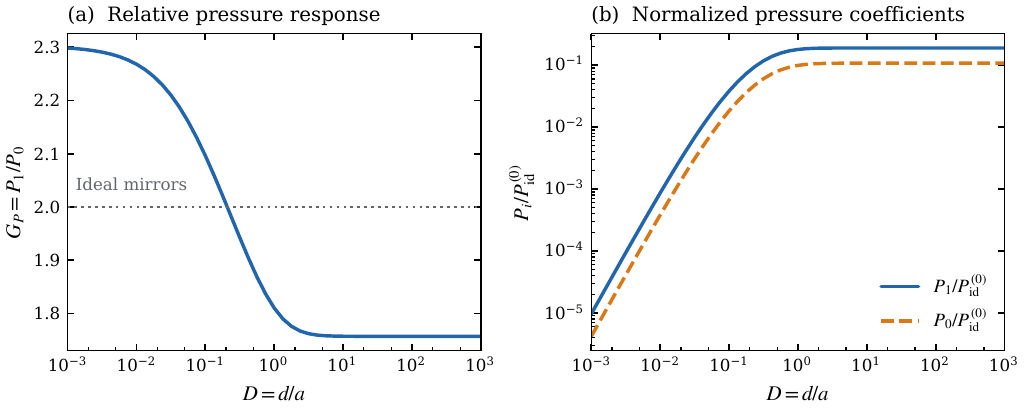}
 \caption{(a) Relative pressure response $G_P$ and (b) normalized pressure coefficients for identical slabs at $\eps_s=5,\Omega=1$. The solid curve in (b) is $S_P=P_1/P_{\rm id}^{(0)}$; the dashed curve is $P_0/P_{\rm id}^{(0)}$. Separation and material parameters are fixed while the physical thickness varies.}\label{fig:absolute}
\end{figure*}

Figure~\ref{fig:absolute} illustrates the distinction established by
Eq.~\eqref{eq:absbounds} for identical slabs with $\eps_s=5$ and $\Omega=1$.
At fixed separation, $G_P$ exceeds 2 for sufficiently thin slabs, but
$S_P=f_P G_P$ becomes small because the conventional attraction is weak.
Both $f_P$ and $S_P$ vanish as $d^2$ in the thin-slab limit at finite
contrast. As the thickness grows, the normalized coefficients approach
their half-space values. The solid curve in panel (b) represents $S_P$; the physical linear
correction in conventional ideal-mirror units is $\lambda S_P$.
The absolute bound limits this electromagnetic contribution, not the
experimental sensitivity, which also depends on noise and mechanical
response.

\section{Angular dependence and material response}\label{sec:discussion}

So far, we have considered a background whose preferred axis
is normal to the slabs. We now examine how the interaction
changes when this axis forms an arbitrary angle with the
normal. Although an oblique background generally couples the
TE and TM channels, the angular dependence of the interaction
energy at first order in $\K$ can be determined directly from
symmetry.

In the absence of Lorentz violation, the system is invariant
under rotations about the slab normal $\bm n$. The most
general linear correction to the interaction energy consistent
with this symmetry is therefore
\[
 \ee(\K)=\ee_0+C\operatorname{Tr}\K
 +L n_iK_{ij}n_j+O(\|\K\|^2),
\]
where $C$ and $L$ depend on the separation, slab thicknesses,
and dielectric properties. Since $\K$ is traceless, the first
correction vanishes. Furthermore, for normal alignment,
$n_iK_{ij}n_j=\lambda$, so comparison with the results
obtained above gives $L=\ee_1=\ee_0G_E$.

For the uniaxial background in Eq.~\eqref{eq:K}, let $\theta$
be the angle between the preferred axis $\bm u$ and the
slab normal $\bm n$, such that $\cos\theta=\bm u\cdot\bm n$.
The tensor contraction then becomes
\[
 n_iK_{ij}n_j
 =\frac{\lambda}{2}(3\cos^2\theta-1)
 =\lambda P_2(\cos\theta),
\]
where $P_2(x)=(3x^2-1)/2$ is the second Legendre polynomial.
The interaction energy for an arbitrary orientation is thus
\begin{equation}\label{eq:angle}
 \ee(\theta)
 =\ee_0\left[1+\lambda G_E P_2(\cos\theta)\right]
 +O(\lambda^2).
\end{equation}
Similarly, the pressure is given by
\[
 P(\theta)
 =P_0\left[1+\lambda G_P P_2(\cos\theta)\right]
 +O(\lambda^2).
\]
For a general symmetric trace-free background, the same argument gives
\begin{equation}\label{eq:pressure-tensor}
 \frac{P(\K)-P_0}{P_0}=G_P\,n_iK_{ij}n_j+O(\|\K\|^2).
\end{equation}
Thus the normal-alignment result determines the modulation of the
fixed-material pressure upon rotating the slab pair. Denoting by
$\delta P_{\rm lin}$ the term linear in $\K$, Eq.~\eqref{eq:absbounds}
implies
\begin{equation}
 |\delta P_{\rm lin}|\le 2|P_{\rm id}^{(0)}|\,|n_iK_{ij}n_j|,
\end{equation}
with strict inequality for a nonzero contraction and finite dielectric
contrast. The angular contraction can vanish or change sign without
altering the normal-alignment coefficients.

The angular dependence of the interaction energy also gives
rise to a torque when both slabs are tilted together relative
to the fixed background, keeping their physical separation,
thicknesses, and material parameters unchanged. The resulting
interaction torque per unit area is
\begin{equation}\label{eq:torque}
 \frac{\tau_\theta}{A}
 =-\frac{\partial\ee}{\partial\theta}
 =\frac32\lambda\ee_0G_E\sin 2\theta
 +O(\lambda^2).
\end{equation}
Since $\ee_0<0$ and $G_E>0$, the interaction energy is
minimized when the preferred axis is normal to the slabs
for positive $\lambda$, and when it lies in the plane of
the slabs for negative $\lambda$.

This torque arises from the orientation of the entire
two-slab system relative to the background, rather than
from a relative rotation of the slabs. It represents only
the contribution associated with their mutual interaction.
A complete mechanical description would also require
accounting for the orientation-dependent energies of the
individual bodies and their mechanical supports.

\subsection{The fixed-material assumption}

The response coefficients and bounds derived here describe partial
responses at fixed intrinsic susceptibility and physical geometry,
within the matter-sector coordinate convention specified in
Sec.~\ref{sec:model}. The same photon background can also modify
electromagnetic binding through its effect on the Coulomb
interaction \cite{Bailey}, thereby changing the optical response
and equilibrium dimensions of a material \cite{Muller2003,Muller}.
These changes can contribute at the same linear order in
$\lambda$ as the electromagnetic correction calculated here.

An experimental prediction therefore requires the corresponding
material response. Changes in susceptibility contribute through
the optical reflection amplitudes, while changes in separation
and thickness contribute through the geometric dependence of the
interaction. Their magnitudes depend on the material and its
mechanical constraints. Equations~\eqref{eq:bounds} and \eqref{eq:absbounds}
characterize the fixed-material contribution; extending the bounds to
the total response requires additional assumptions about these
optical and geometric effects.

\section{Conclusions}
We have studied the zero-temperature Casimir--Lifshitz
interaction between dispersive dielectric slabs of finite
thickness in a homogeneous Lorentz-violating photon background.
Within the parity-even, trace-free sector of the minimal
Standard-Model Extension, we have determined the linear
corrections to the interaction energy per unit area and the
normal pressure, accounting for the modifications of
electromagnetic propagation and reflection while keeping
the intrinsic material response and physical geometry fixed.

Writing the energy and pressure as
$\ee=\ee_0+\lambda\ee_1+O(\lambda^2)$ and
$P=P_0+\lambda P_1+O(\lambda^2)$, where $\lambda$ is
the longitudinal eigenvalue of the uniaxial background
tensor, we have introduced the dimensionless response
coefficients $G_E=\ee_1/\ee_0$ and $G_P=P_1/P_0$.
For a background axis normal to the slabs, both coefficients
satisfy the strict bounds $1<G_E,G_P<3$ for passive
dielectrics under the stated regularity assumptions,
regardless of whether the slabs have different thicknesses
or dielectric spectra. These bounds are optimal. The lower
endpoint is approached by dilute dielectrics in the
nonretarded regime, while the upper endpoint is approached
by thin slabs in the retarded regime at increasing dielectric
contrast. Taking the large-contrast limit before the
thin-slab limit instead recovers the ideal-mirror
result $G_E=G_P=2$.

Although the relative response of a dielectric can exceed
that of ideal mirrors, this enhancement does not translate
into a larger absolute correction to the interaction.
The normalized linear coefficients
$S_E=\ee_1/\ee_{\rm id}^{(0)}$ and
$S_P=P_1/P_{\rm id}^{(0)}$, where $\ee_{\rm id}^{(0)}$
and $P_{\rm id}^{(0)}$ denote the conventional energy
per unit area and pressure between ideal mirrors at the
same separation, satisfy the optimal global bounds
$0<S_E,S_P<2$. Thus, the magnitude of either linear
correction is strictly smaller than its ideal-mirror
counterpart. In particular, reducing the slab thickness
at fixed dielectric contrast can yield a relative response
above the ideal-mirror value while the absolute pressure
correction tends to zero.

For identical single-resonance dielectrics, we have also
proved that the strictly dilute response coefficients
increase with thickness at finite retardation.
This behavior arises from the redistribution of momentum
contributions to the interaction as the thickness increases.
An expansion through cubic order in susceptibility,
independently derived using the electromagnetic Green
tensor, identifies finite-contrast contributions that
can reverse this trend. The full scattering calculation
and the analysis of the thickness derivatives near the
thin-slab and half-space limits establish the existence
of intermediate minima and a shallow maximum in the
relative energy response.

Finally, rotational covariance determines the linear
angular dependence of the interaction energy and pressure,
which is proportional to the second Legendre polynomial
$P_2(\cos\theta)$, with $\theta$ the angle between the
background axis and the slab normal. The corresponding
interaction torque describes the tendency of the slab
pair to align relative to the preferred background axis.
The results obtained here establish general restrictions
on the electromagnetic contribution to the Casimir--Lifshitz
response to Lorentz violation. Their application to
experimental tests requires accounting also for changes
in the optical properties and mechanical dimensions
of the materials induced by the same background.

\appendix
\numberwithin{equation}{section}
\renewcommand{\theequation}{\thesection\arabic{equation}}

\section{Proof of the response bounds}
\label{app:bounds}

In this appendix we establish the relative and absolute bounds stated
in Eqs.~\eqref{eq:bounds} and \eqref{eq:absbounds}. The strategy is to control the linear
variation of the reflection amplitude of each slab and then
determine how these variations affect the interaction kernels.
The upper and lower bounds are obtained using different
integration variables, chosen to make the relevant contributions
explicit. Throughout this appendix, an overdot denotes
differentiation with respect to $\lambda$ at $\lambda=0$,
with the specified integration variables held fixed.

We begin by introducing a common parametrization of the TE
and TM reflection amplitudes in the transformed variables
of Sec.~\ref{sec:bounds}. Let $\RR=|R|$ and $r$ denote the
reflection magnitudes of a finite slab and a single interface,
respectively. Both polarizations can be written in the form
\begin{align}
 m&=\sqrt{\eta\zeta},\qquad
 r=\frac{\sqrt{\eta}-\sqrt{\zeta}}
        {\sqrt{\eta}+\sqrt{\zeta}},
 \qquad x=qd,\\
 \RR&=\frac{r(1-Z)}{1-r^2Z},
 \qquad Z=e^{-2mx},
 \label{eq:ricR}
\end{align}
where $\eta\ge\zeta>0$ and $m=q_{j,\sigma}/q$.
The corresponding parameters are
\[
 \begin{array}{lll}
 \TE: & \eta=1+\chi(1+\lambda/2)T,
      & \zeta=1,\\[2pt]
 \TM: & \eta=\bar\eps_t,
      & \zeta=T+U/\bar\eps_z,
 \end{array}
\]
with all expressions retained through first order in $\lambda$.
Here $T=t^2$ and $U=1-T$, as in Sec.~\ref{sec:bounds}.
The index labeling the slab is suppressed whenever no
ambiguity arises.

This parametrization is particularly useful because the
dependence of $\RR$ on $\eta$ and $\zeta$ can be studied
without treating the two polarizations separately.
Differentiating Eq.~\eqref{eq:ricR} with respect to $x$,
and using the relations
\[
 \eta=m\frac{1+r}{1-r},
 \qquad
 \zeta=m\frac{1-r}{1+r},
\]
we find that the reflection magnitude satisfies the
Riccati equation
\begin{equation}\label{eq:ric}
 \partial_x\RR
 =\frac{\eta}{2}(1-\RR)^2
 -\frac{\zeta}{2}(1+\RR)^2,
 \qquad \RR(0)=0.
\end{equation}

To determine how the reflection magnitude changes with
the two constitutive parameters, we differentiate
Eq.~\eqref{eq:ric} separately with respect to $\eta$
and $\zeta$, at fixed $x$. The resulting equations are
\begin{align*}
 \partial_x(\partial_\eta\RR)
 &=\mathcal A\,\partial_\eta\RR
   +\frac12(1-\RR)^2,\\
 \partial_x(\partial_\zeta\RR)
 &=\mathcal A\,\partial_\zeta\RR
   -\frac12(1+\RR)^2,
\end{align*}
where
\[
 \mathcal A=-\eta(1-\RR)-\zeta(1+\RR).
\]
Since $\RR(0;\eta,\zeta)=0$ for all admissible values of
$\eta$ and $\zeta$, both parameter derivatives vanish at
$x=0$. The integrating-factor solutions of the above
equations therefore have the signs of their respective
source terms, giving
\[
 \partial_\eta\RR\ge0,\qquad
 \partial_\zeta\RR\le0.
\]
Thus, increasing $\eta$ or decreasing $\zeta$ enhances
the reflection magnitude of the slab.

\subsection{Single-slab estimate}

The preceding monotonicity properties determine the signs
of the derivatives of $\RR$. To establish quantitative
bounds on the interaction, we need the stronger estimate
\begin{equation}\label{eq:lemma}
 0\le(\eta-\zeta)\partial_\eta\RR
 \le\RR(1-\RR^2).
\end{equation}
We derive this inequality directly from the finite-slab
reflection amplitude.

Introduce the differential operator
$\mathcal D=(\eta-\zeta)\partial_\eta$.
The definitions of $r$ and $m$ give
\[
 \frac{\mathcal Dr}{r}=\frac{1-r}{1+r},
 \qquad
 \frac{\mathcal Dm}{m}=\frac{2r}{(1+r)^2}.
\]
Since $Z=e^{-2mx}$, its variation at fixed $x$ is
\[
 \mathcal DZ=-2xZ\mathcal Dm
 =-\frac{4rmxZ}{(1+r)^2}.
\]
The remaining derivatives follow from
Eq.~\eqref{eq:ricR}:
\begin{align}
 \partial_r\RR
 &=\frac{(1-Z)(1+r^2Z)}{(1-r^2Z)^2},\\
 \partial_Z\RR
 &=-\frac{r(1-r^2)}{(1-r^2Z)^2},\\
 1-\RR^2
 &=\frac{(1-r^2)(1-r^2Z^2)}{(1-r^2Z)^2}.
\end{align}

Combining these expressions through the chain rule,
\[
 \mathcal D\RR
 =\partial_r\RR\,\mathcal Dr
  +\partial_Z\RR\,\mathcal DZ,
\]
and dividing by $\RR(1-\RR^2)$, we obtain
\begin{align}
 \frac{\mathcal D\RR}{\RR(1-\RR^2)}
 ={}&\frac{1-r^2Z}
 {(1+r)^2(1-r^2Z^2)}
 \nonumber\\
 &\times
 \left(1+r^2Z+\frac{4rmxZ}{1-Z}\right).
\end{align}

The exponential dependence of $Z$ implies
\[
 \frac{2mxZ}{1-Z}
 =\frac{2mx}{e^{2mx}-1}\le1.
\]
Consequently, the expression in parentheses is bounded
above by $1+r^2Z+2r$. The identity
\begin{align}
 &(1+r)^2(1-r^2Z^2)\nonumber\\
 &\quad-(1-r^2Z)(1+r^2Z+2r)\nonumber\\
 &=r^2(1-Z)(1+Z+2rZ)\ge0
\end{align}
then shows that the ratio cannot exceed unity.
Its nonnegativity follows from
$\partial_\eta\RR\ge0$, completing the proof of
Eq.~\eqref{eq:lemma}. Cases in which the reflection
magnitude vanishes are included by continuity.

\subsection{Upper bounds at fixed transformed variables}

We first establish the upper bound by keeping the transformed
variables $q$ and $t$ fixed. In these variables, the propagation
factor across the vacuum gap is independent of $\lambda$
at first order, while the integration measure contains the
factor $1+2\lambda$ in Eq.~\eqref{eq:jac}. The remaining
dependence on $\lambda$ enters through the slab reflection
amplitudes.

To isolate the explicit background dependence of the
constitutive parameters, we temporarily hold $\chi$ fixed.
For TE polarization, the parameters satisfy
\[
 \dot\eta=\frac{\eta-\zeta}{2},
 \qquad \dot\zeta=0.
\]
For TM polarization, we have
\[
 \dot\eta=\frac{\chi}{2}
 \le\frac{\eta-\zeta}{2},
 \qquad
 \dot\zeta=\frac{U\chi}{\eps^2}\ge0.
\]
The inequality for $\dot\eta$ follows from
$\eta-\zeta=\chi(1+U/\eps)$ at $\lambda=0$.

Using the monotonicity properties derived from
Eq.~\eqref{eq:ric}, together with the single-slab estimate
in Eq.~\eqref{eq:lemma}, we therefore find
\[
 \left.\dot\RR\right|_\chi
 =\partial_\eta\RR\,\dot\eta
 +\partial_\zeta\RR\,\dot\zeta
 \le\frac12\RR(1-\RR^2)
\]
for either polarization.

We now restore the frequency dependence of the
susceptibility. At fixed $q$ and $t$, the full linear
variation of the reflection magnitude is
\[
 \dot\RR=\left.\dot\RR\right|_\chi
 +\partial_\chi\RR\,\dot\chi.
\]
Since the physical frequency is given by
\[
 \xi=\frac{cqt}{\sqrt{1-\lambda}},
\]
we have
\[
 \dot\chi=\frac{\xi}{2}\partial_\xi\chi\le0,
\]
where the last inequality follows from the positive spectral
representation in Eq.~\eqref{eq:spectral}. Increasing $\chi$
increases $\eta$ in both polarizations and decreases $\zeta$
in TM. Hence, the monotonicity properties of $\RR$ imply
$\partial_\chi\RR\ge0$. The contribution associated with
the frequency shift is therefore nonpositive, and the
full derivative satisfies
\[
 \dot\RR\le\frac12\RR(1-\RR^2).
\]

Consider now the round-trip factor for a given polarization,
\[
 X=\RR_1\RR_2e^{-2qa},
\]
where quantities without an explicit $\lambda$ dependence
are evaluated at $\lambda=0$. Applying the preceding
inequality to both slabs gives
\[
 \dot X
 \le\frac{X}{2}
 \left[(1-\RR_1^2)+(1-\RR_2^2)\right].
\]
Furthermore,
\[
 \frac{\RR_1^2+\RR_2^2}{2}
 \ge\RR_1\RR_2\ge X,
\]
and therefore
\begin{equation}\label{eq:Xupper}
 \dot X
 \le X\left[1-\frac{\RR_1^2+\RR_2^2}{2}\right]
 \le X(1-X).
\end{equation}

The connection with the interaction energy and pressure
is made through the nonnegative kernels
\[
 W_E(X)=-\ln(1-X),
 \qquad
 W_P(X)=\frac{X}{1-X}.
\]
Their derivatives with respect to $\lambda$ are
\[
 \dot W_E=\frac{\dot X}{1-X},
 \qquad
 \dot W_P=\frac{\dot X}{(1-X)^2}.
\]
Since $0\le X<1$, Eq.~\eqref{eq:Xupper} implies
\[
 \dot W_E\le X\le W_E,
 \qquad
 \dot W_P\le W_P.
\]

To establish strict inequalities, we examine the two
kernels separately. For the energy, the series expansion
of $-\ln(1-X)$ implies $X<-\ln(1-X)$ whenever
$0<X<1$. Consequently,
\[
 \dot W_E\le X<W_E.
\]
For the pressure, we return to Eq.~\eqref{eq:Xupper}.
Since $a>0$ and $q>0$, the propagation factor satisfies
$e^{-2qa}<1$. Thus, wherever $X>0$,
\[
 \frac{\RR_1^2+\RR_2^2}{2}
 \ge\RR_1\RR_2>X,
\]
so that
\[
 \dot X<X(1-X).
\]
It follows that
\[
 \dot W_P=\frac{\dot X}{(1-X)^2}
 <\frac{X}{1-X}=W_P.
\]

Having established the bounds on both interaction kernels,
we now turn to the relative response coefficients.
Expanding the energy and pressure in the transformed
variables through first order in $\lambda$, we obtain
\[
 G=2+
 \frac{\displaystyle
 \sum_\sigma\int_0^\infty q^n\dd q
 \int_0^1\dd t\,\dot W_\sigma}
 {\displaystyle
 \sum_\sigma\int_0^\infty q^n\dd q
 \int_0^1\dd t\,W_\sigma},
\]
where $(G,W,n)=(G_E,W_E,2)$ for the energy and
$(G_P,W_P,3)$ for the pressure.
The first term comes from the transformed integration
measure, while the ratio accounts for the variation of
the interaction kernel.

For a nonzero interaction, the strict inequalities
$\dot W_E<W_E$ and $\dot W_P<W_P$ hold on a set
of positive integration measure. Consequently, the
ratio of integrals is strictly smaller than unity
in both cases, and we obtain
\[
 G_E<3,\qquad G_P<3.
\]

The first inequality in Eq.~\eqref{eq:Xupper} also controls the
absolute response. Write $X_{\rm id}=e^{-2qa}$, so that
$X=\RR_1\RR_2 X_{\rm id}$ and $0\le X<X_{\rm id}<1$ for $q>0$.
Using $(\RR_1^2+\RR_2^2)/2\ge\RR_1\RR_2$ gives
\begin{align}
 \dot X&\le X(1-X/X_{\rm id})\nonumber\\
 &\le X_{\rm id}-X.\label{eq:absX}
\end{align}
Both $W_E$ and $W_P$ are increasing convex functions. In particular,
$W'(X)>0$ and
$W'(X)(X_{\rm id}-X)\le W(X_{\rm id})-W(X)$.
Multiplying Eq.~\eqref{eq:absX} by $W'(X)$ and including the
linear measure contribution yields
\begin{equation}\label{eq:absW}
 2W(X)+\dot W\le W(X)+W(X_{\rm id}).
\end{equation}
The inequality is strict for $X<X_{\rm id}$ because the second
inequality in Eq.~\eqref{eq:absX} is then strict. The same positive
radial weights $q^n$ appear in the dielectric and conventional
ideal-mirror integrals. Consequently, dividing the integrated estimate
by the ideal-mirror kernel integral gives
\begin{equation}
 S_E<1+f_E,\qquad S_P<1+f_P.
\end{equation}
The relative lower and upper bounds give $f_E<S_E<3f_E$ and
$f_P<S_P<3f_P$. Combining these establishes Eq.~\eqref{eq:absbounds},
using the lower-bound proof below. The ideal-reflection limiting
argument in the final subsection of this appendix shows that
$S_E,S_P\to2$ along the same ideal-mirror sequence.

\subsection{Lower bound at fixed physical frequency}

To establish the lower bound, it is advantageous to
keep the physical frequency $\xi$ fixed. This removes
the frequency-shift contribution to the susceptibility
and makes explicit a positive contribution associated
with the lower limit of the momentum integral.

To first order in $\lambda$, we introduce
\[
 q^2=(1-\lambda)s^2+(1-3\lambda/2)k^2,
 \qquad s=\xi/c.
\]
The transverse momentum measure and its lower integration
limit become
\[
 k\dd k=(1+3\lambda/2)q\dd q,
 \qquad
 q_{\min}=s\sqrt{1-\lambda}.
\]
At fixed $q$ and $\xi$, we have
\[
 T=\frac{(1-\lambda)s^2}{q^2},
 \qquad \dot T=-T,\qquad \dot U=T,
\]
while $\dot\chi=0$.

For TE polarization, these relations give
\[
 \dot\eta=-\frac{\eta-\zeta}{2},
 \qquad \dot\zeta=0.
\]
The single-slab estimate in Eq.~\eqref{eq:lemma}
therefore immediately yields
\begin{equation}\label{eq:TEbound}
 \dot\RR_{\TE}
 \ge-\frac12\RR_{\TE}(1-\RR_{\TE}^2).
\end{equation}

The TM channel requires a more detailed estimate
because both Riccati parameters vary with $\lambda$.
At $\lambda=0$, the internal decay factor and the
interface reflection magnitude satisfy
\[
 m^2=1+\chi T,\qquad
 r=\frac{\eps-m}{\eps+m}.
\]
Differentiating
$m^2=\bar\eps_t(T+U/\bar\eps_z)$ and the corresponding
interface reflection amplitude at fixed $q,\xi$ gives
\begin{align}
 \dot m
 &=\frac{\chi}{4m}
   \left(-T+\frac{3U}{\eps}\right),
 \qquad \dot{\bar\eps}_t=\frac{\chi}{2},\\
 \dot r
 &=\frac{1-r^2}{2}
 \left(\frac{\dot{\bar\eps}_t}{\eps}
       -\frac{\dot m}{m}\right),\\
 \frac{\dot{\bar\eps}_t}{\eps}
 -\frac{\dot m}{m}
 &=\frac{\chi[(3\eps+1)T-1]}
        {4\eps m^2}.
\end{align}

These expressions show that the interface reflection
magnitude can either increase or decrease, depending
on $T$ and the dielectric contrast. We introduce the
nonnegative quantity
\[
 b_*=\max(1-2\eps T,0),
\]
which is distinct from the decay coefficients in
Sec.~\ref{sec:scattering}. We shall establish the
following estimate for the TM reflection magnitude:
\begin{equation}\label{eq:TMbound}
 \dot\RR_{\TM}
 \ge-\frac14b_*\RR_{\TM}(1-\RR_{\TM}^2).
\end{equation}

Consider first the region $T<1/(3\eps+1)$, in which
$\dot r<0$ for nonzero contrast. In this region,
$\dot m>0$, so the change in the internal propagation
factor contributes positively to $\dot\RR$.
It is therefore sufficient to bound the decrease of
the interface reflection magnitude. The required
inequality is
\begin{equation}
 \frac{\chi[1-(\eps+1)T]}{4\eps m^2}
 \le\frac{r}{2(1+r^2)}.
\end{equation}

To verify it, we use
\[
 \frac{r}{2(1+r^2)}
 =\frac{\eps^2-m^2}{4(\eps^2+m^2)}.
\]
After multiplication by the positive denominators,
the difference between the right- and left-hand
sides has numerator
\[
 \eps m^2(\eps^2-m^2)
 -\chi[1-(\eps+1)T](\eps^2+m^2).
\]
Substituting $\eps=1+\chi$ and $m^2=1+\chi T$,
and removing the common factor $\chi>0$, this
numerator reduces to
\[
 \chi+\chi T^2
 +T(2\chi^3+7\chi^2+6\chi+3)\ge0.
\]
The inequality thus holds throughout the region
under consideration.

Furthermore, in the same region,
\[
 \frac{1-(3\eps+1)T}{1-(\eps+1)T}
 =1-\frac{2\eps T}{1-(\eps+1)T}
 \le b_*.
\]
Combining the two estimates with the expression
for $\dot r$ gives
\[
 \dot r\ge
 -\frac{b_*r(1-r^2)}{4(1+r^2)}.
\]

The derivative of the finite-slab reflection magnitude
can now be written as
\[
 \dot\RR
 =\partial_r\RR\,\dot r+\partial_m\RR\,\dot m.
\]
Since $\partial_m\RR\ge0$ and $\dot m>0$,
the second term is nonnegative. Using
Eq.~\eqref{eq:ricR}, we also find
\begin{equation}
 \frac{r(1-r^2)\partial_r\RR}
      {\RR(1-\RR^2)}
 =\frac{1-r^4Z^2}{1-r^2Z^2}
 \le1+r^2.
\end{equation}
It follows that
\[
 \dot\RR
 \ge-\frac{b_*}{4}\RR(1-\RR^2),
\]
which establishes Eq.~\eqref{eq:TMbound} in the
region where $\dot r<0$.

For $T\ge1/(3\eps+1)$, the interface reflection
magnitude satisfies $\dot r\ge0$.
If $\dot m\ge0$, both terms in the expression for
$\dot\RR$ are nonnegative. If instead $\dot m<0$,
the expression for $\dot m$ implies
\[
 T>\frac{3}{\eps+3}>\frac{1}{\eps+1}.
\]
In this case, it is more convenient to return
to the Riccati parameters, which obey
\[
 \dot\eta=\frac{\chi}{2}>0,\qquad
 \dot\zeta=\frac{\chi}{\eps^2}(U-\eps T)<0.
\]
Their monotonicity properties again imply
$\dot\RR\ge0$. This completes the proof of
Eq.~\eqref{eq:TMbound} over the full angular domain.

\medskip

The separate TE and TM estimates are now combined
to obtain a stronger bound on the total interaction.
The essential observation is that the TE reflection
magnitude is no larger than the TM magnitude,
and that their ratio is related to the factor $b_*$
appearing in Eq.~\eqref{eq:TMbound}.

At $\lambda=0$, the internal decay rates of the two
polarizations coincide. The corresponding interface
reflection magnitudes are
\[
 r_{\TE}=\frac{m-1}{m+1},
 \qquad
 r_{\TM}=\frac{\eps-m}{\eps+m}.
\]
Since $m^2\le\eps$, we have $r_{\TE}\le r_{\TM}$.
For each slab, introduce the ratio
\[
 \alpha_j=\frac{\RR_{j,\TE}}{\RR_{j,\TM}}.
\]
Frequencies at which either slab has zero contrast
can be omitted when forming these ratios, since they
give no contribution to the interaction.

The finite-slab amplitudes have the same propagation
factor $Z$ in both polarizations at $\lambda=0$.
Equation~\eqref{eq:ricR} therefore gives
\begin{align}
 \alpha_j
 &\le\frac{r_{j,\TE}}{r_{j,\TM}}\nonumber\\
 &=\frac{T(\eps_j+m_j)^2}
 {(m_j+1)^2(\eps_j+1-T)}
 \nonumber\\
 &\le\min(1,\eps_jT).
\end{align}
The first inequality follows from
$1-r_{j,\TE}^2Z\ge1-r_{j,\TM}^2Z$.
The explicit expression for the ratio is obtained
using
\[
 m_j^2-1=\chi_jT,\qquad
 \eps_j^2-m_j^2=\chi_j(\eps_j+1-T).
\]
Finally, the inequalities
$\eps_j+m_j\le\eps_j(m_j+1)$ and
$\eps_j+1-T\ge\eps_j$ give the upper estimate
$\alpha_j\le\eps_jT$.

Defining $\alpha=\alpha_1\alpha_2$, we have
$0\le\alpha\le1$ and
\[
 X_{\TE}=\alpha X_{\TM}.
\]
Moreover, the bound on $\alpha_j$ implies
\[
 b_{*,j}\le1-\alpha_j\le1-\alpha.
\]
Thus the possible decrease of the TM reflection
magnitude is restricted by the relative strengths
of the two polarization channels.

Applying Eqs.~\eqref{eq:TEbound} and
\eqref{eq:TMbound} to both slabs, and using
\[
 (1-\RR_1^2)+(1-\RR_2^2)\le2(1-X),
\]
we obtain
\begin{align}
 \dot X_{\TE}
 &\ge-X_{\TE}(1-X_{\TE}),\\
 \dot X_{\TM}
 &\ge-\frac12(1-\alpha)
 X_{\TM}(1-X_{\TM}).
\end{align}

For either interaction kernel, these inequalities imply
\[
 \dot W_{\TE}\ge-W_{\TE},
 \qquad
 \dot W_{\TM}\ge-\frac12(1-\alpha)W_{\TM}.
\]
For the energy kernel, this follows additionally from
$X\le-\ln(1-X)$.

Both $W_E(X)$ and $W_P(X)$ are convex functions
with $W(0)=0$. Since $X_{\TE}=\alpha X_{\TM}$,
convexity gives
\[
 W_{\TE}=W(\alpha X_{\TM})
 \le\alpha W(X_{\TM})
 =\alpha W_{\TM}.
\]
Combining the lower estimates for the two polarization
channels, we find
\begin{align*}
 &\dot W_{\TE}+\dot W_{\TM}
 +\frac12(W_{\TE}+W_{\TM})\\
 &\quad\ge
 -W_{\TE}-\frac12(1-\alpha)W_{\TM}
 +\frac12(W_{\TE}+W_{\TM})\\
 &\quad=
 \frac12(\alpha W_{\TM}-W_{\TE})\ge0.
\end{align*}
Consequently,
\begin{equation}\label{eq:lowerW}
 \sum_\sigma\dot W_\sigma
 \ge-\frac12\sum_\sigma W_\sigma.
\end{equation}

It remains to account for the integration measure
and the moving lower integration limit.
Apart from the overall physical prefactors, the
energy and pressure integrals have the form
\[
 I_n(\lambda)=
 \left(1+\frac32\lambda\right)
 \int_0^\infty\dd\xi
 \int_{q_{\min}(\lambda)}^\infty q^n\dd q
 \sum_\sigma W_\sigma,
\]
through first order in $\lambda$, where $n=1$ for
the energy and $n=2$ for the pressure. Since
$q_{\min}=s\sqrt{1-\lambda}$, we have
\[
 \left.\partial_\lambda q_{\min}\right|_0
 =-\frac{s}{2}.
\]
Differentiating the integral thus gives
\begin{align*}
 \dot I_n
 ={}&\frac32 I_n(0)
 +\int_0^\infty\dd\xi
 \int_s^\infty q^n\dd q
 \sum_\sigma\dot W_\sigma\\
 &+\frac12\int_0^\infty\dd\xi\,s^{n+1}
 \sum_\sigma W_\sigma\big|_{q=s}.
\end{align*}
The last term,
\begin{equation}
 \frac12\int_0^\infty\dd\xi\,s^{n+1}
 \sum_\sigma W_\sigma\big|_{q=s},
\end{equation}
is the contribution from the moving lower
integration limit. It is positive because the
kernels are nonnegative. Moreover, it is strictly
positive whenever both slabs have nonzero contrast
on a common set of positive measure at $\xi>0$:
the point $q=s$ corresponds to normal incidence,
at which both slabs reflect for positive thicknesses.

Equation~\eqref{eq:lowerW} bounds the second term
in $\dot I_n$ from below by $-I_n(0)/2$.
Combining this result with the measure contribution
and the positive boundary term yields
\[
 G=\frac{\dot I_n}{I_n(0)}
 \ge 1+
 \frac{\displaystyle
 \frac12\int_0^\infty\dd\xi\,s^{n+1}
 \sum_\sigma W_\sigma\big|_{q=s}}
 {I_n(0)}>1.
\]
We therefore conclude that
\[
 G_E>1,\qquad G_P>1.
\]
Together with the upper estimates, this establishes
Eq.~\eqref{eq:bounds}. The limiting sequences that
approach the two endpoints are discussed in
Sec.~\ref{sec:limits}.

\subsection{Control of derivatives and limiting procedures}

The preceding derivations involve differentiation under the
scattering integrals and, in establishing the optimality of
the bounds, limits of large dielectric contrast. To justify
these operations, we show that the derivatives of the
interaction kernels are bounded by integrable functions
that are independent of the dielectric contrast and slab
thickness.

A useful consequence of the positive spectral
representation in Eq.~\eqref{eq:spectral} is
\begin{equation}\label{eq:spectral_slope}
 0\le-\xi\partial_\xi\chi(i\xi)\le2\chi(i\xi).
\end{equation}
Indeed, differentiating the spectral representation gives
\[
 -\xi\partial_\xi\chi(i\xi)
 =\frac{2}{\pi}\int_0^\infty
 \frac{\omega\operatorname{Im}\eps(\omega)}
      {\omega^2+\xi^2}
 \frac{2\xi^2}{\omega^2+\xi^2}\,\dd\omega.
\]
The additional spectral factor lies between zero and
two, which proves Eq.~\eqref{eq:spectral_slope}.

At fixed transformed variables $q,t$, we have
$\dot\chi=\xi\partial_\xi\chi/2$, and therefore
\[
 -\chi\le\dot\chi\le0.
\]
Substitution into the expressions for the Riccati
parameters yields
\[
 \left|\frac{\dot\eta}{\eta}\right|\le\frac12
\]
for both polarizations, while
\[
 \dot\zeta_{\TE}=0,\qquad
 0\le\frac{\dot\zeta_{\TM}}{\zeta_{\TM}}\le2.
\]
These inequalities hold independently of the magnitude
of the susceptibility.

To translate them into bounds on the reflection
amplitudes, we regard $r$ and $m$ as independent
parameters in Eq.~\eqref{eq:ricR}, with $x$ fixed.
The identity
\begin{align*}
 &(1-r^2Z)^2-(1-r^2)(1-Z)(1+r^2Z)\\
 &\hspace{12mm}
 =r^2(1-Z)^2+Z(1-r^2)^2\ge0
\end{align*}
implies
\[
 0\le(1-r^2)\partial_r\RR\le1.
\]
Similarly, differentiating the propagation factor
with respect to $m$ gives
\[
 m\partial_m\RR
 =\frac{-r(1-r^2)Z\ln Z}{(1-r^2Z)^2}.
\]
Using $-Z\ln Z\le1-Z$ and the preceding identity,
we obtain the two estimates
\begin{equation}\label{eq:reflection_uniform}
 0\le(1-r^2)\partial_r\RR\le1,
 \qquad
 0\le m\partial_m\RR\le1.
\end{equation}

The derivatives of $m$ and $r$ with respect to
$\lambda$ follow directly from their definitions:
\begin{align*}
 \frac{\dot m}{m}
 &=\frac12\left(
 \frac{\dot\eta}{\eta}+\frac{\dot\zeta}{\zeta}
 \right),\\
 \frac{\dot r}{1-r^2}
 &=\frac14\left(
 \frac{\dot\eta}{\eta}-\frac{\dot\zeta}{\zeta}
 \right).
\end{align*}
Consequently, the chain rule and
Eq.~\eqref{eq:reflection_uniform} imply
\[
 |\dot\RR|
 \le\frac{|\dot r|}{1-r^2}
     +\left|\frac{\dot m}{m}\right|
 \le\frac{15}{8}.
\]
This bound is independent of both slab thickness
and dielectric contrast.

Since $0\le\RR_j\le1$, the derivative of the
round-trip factor satisfies
\[
 |\dot X|\le\frac{15}{4}e^{-2qa}.
\]
Together with $X\le e^{-2qa}$, this gives the
following upper bounds on the derivatives of the
interaction kernels:
\begin{align}
 |\dot W_E|
 &\le\frac{15e^{-2qa}}
 {4(1-e^{-2qa})},\nonumber\\
 |\dot W_P|
 &\le\frac{15e^{-2qa}}
 {4(1-e^{-2qa})^2}.
 \label{eq:kernel_majorants}
\end{align}

The functions on the right-hand sides are integrable
with their respective radial measures. Near $q=0$,
they behave as $q^{-1}$ and $q^{-2}$, respectively.
Multiplication by $q^2\dd q$ for the energy and
$q^3\dd q$ for the pressure therefore gives finite
contributions near the origin. At large $q$,
convergence is ensured by the exponential factor
$e^{-2qa}$.

To justify differentiation in a neighborhood of
$\lambda=0$, it is useful to express the first-order
transformation used above as the expansion of an
exact change of integration variables within the
constitutive model. For each polarization, write
\[
 q_{0,\sigma}^2
 =\gamma_s s^2+\gamma_{k,\sigma}k^2,
\]
where
\[
 \gamma_s=\frac{e_{t,0}}{\nu_t},
 \qquad
 \gamma_{k,\TE}=\frac{\nu_z}{\nu_t},
 \qquad
 \gamma_{k,\TM}=\frac{e_{t,0}}{e_{z,0}}.
\]
Introducing $S=\sqrt{\gamma_s}s$ and
$k'=\sqrt{\gamma_{k,\sigma}}k$ separately for each
polarization gives the exact relation
$q=\sqrt{S^2+k'^2}=q_{0,\sigma}$.
The corresponding normalized permittivities are
$e_{t,j}/e_{t,0}$ and $e_{z,j}/e_{z,0}$.
The integration measure becomes
\[
 \dd\xi\,k\dd k
 =\frac{c\,q^2\dd q\,\dd t}
 {\sqrt{\gamma_s}\gamma_{k,\sigma}}.
\]
Expanding through first order in $\lambda$ recovers
the common transformation and Jacobian in
Eq.~\eqref{eq:jac} for both polarizations.

In a sufficiently small neighborhood of $\lambda=0$,
the vacuum constitutive coefficients remain uniformly
positive. Together with Eq.~\eqref{eq:spectral_slope},
this ensures that the logarithmic derivatives of the
Riccati parameters remain bounded independently of
the susceptibility. The reflection and kernel estimates
therefore extend to this neighborhood, with suitably
enlarged constants. The derivatives of the integrands
are thus bounded by integrable functions independent
of $\lambda$, which justifies differentiation under
the scattering integrals.

At fixed physical frequency, the corresponding
first-order estimates are
\[
 \left|\frac{\dot\eta}{\eta}\right|\le\frac12,
 \qquad
 \left|\frac{\dot\zeta}{\zeta}\right|\le1.
\]
Hence the integrable bounds in
Eq.~\eqref{eq:kernel_majorants} also apply to the
derivation of the lower bound.
At $\lambda=0$, the integration domain satisfies
$0\le\xi\le cq$, so integration over $\xi$ supplies
one additional power of $q$, recovering the radial
measures considered above. In a neighborhood of
$\lambda=0$, the exact transformation gives the domain
$0\le\xi\le cq/\sqrt{\gamma_s}$. Since $\gamma_s$
remains bounded away from zero, the same convergence
argument applies. The contribution from the moving
lower integration limit is also finite, as follows from
\[
 W_E\le-\ln(1-e^{-2qa}),
 \qquad
 W_P\le\frac{e^{-2qa}}{1-e^{-2qa}}.
\]

Finally, because the preceding bounds are independent
of the dielectric contrast, they also justify taking
the ideal-reflection limit under the integrals.
In the retarded regime, at fixed positive thickness
and for almost every $q,t$, increasing the static
permittivity gives $r\to1$, $m\to\infty$, and
$Z\to0$ in both polarizations. The reflection magnitude
therefore approaches unity, $\RR\to1$.
Furthermore, the quantities $\dot r/(1-r^2)$ and
$\dot m/m$ remain bounded, while the corresponding
factors $(1-r^2)\partial_r\RR$ and
$m\partial_m\RR$ vanish in this limit. The chain
rule then gives $\dot\RR\to0$.

By the dominated convergence theorem, the contribution
from the variation of the reflection amplitudes vanishes
after integration, leaving only the linear correction
from the transformed measure. This recovers the
ideal-mirror response $G_E=G_P=2$, as discussed in
Sec.~\ref{sec:limits}.

\section{Weak-contrast expansion and monotonicity}
\label{app:weak}

In this appendix we examine the dependence of the relative
response on the dielectric contrast and slab thickness.
We first derive the expansion of the interaction energy
through cubic order in the static susceptibility, obtaining
the coefficients introduced in Eq.~\eqref{eq:weak}.
We then show that, in the strictly dilute limit, the relative
energy and pressure response coefficients increase
monotonically with thickness at finite retardation.
Throughout the calculation, terms are retained through first
order in $\lambda$, and the expansion in $\chi_s$ is performed
at fixed positive $D$ and $\Omega$.

We consider identical oscillator slabs and use the transformed
variables of Sec.~\ref{sec:bounds}, with
\[
 p=aq,\qquad T=t^2,\qquad U=1-T.
\]
It is convenient to introduce the functions
\[
 h=\frac{1}{1+(pt/\Omega)^2},
 \qquad l=1-h.
\]
As discussed in Sec.~\ref{sec:numerics}, the susceptibility
evaluated at the physical frequency in the transformed
variables is
\[
 \chi=\chi_s h(1-\lambda l)+O(\lambda^2\chi_s).
\]

We begin with the dimensionless internal decay rates
$m_\sigma=q_{j,\sigma}/q$. In terms of the normalized
permittivities introduced in Sec.~\ref{sec:bounds},
these are given by
\[
 m_{\TE}^2=\bar\eps_t T+U,\qquad
 m_{\TM}^2=\bar\eps_t
 \left(T+\frac{U}{\bar\eps_z}\right).
\]
Substituting the expressions for $\bar\eps_t$ and
$\bar\eps_z$ and retaining terms through first order
in $\lambda$ gives
\begin{align}
 m_{\TE}^2&=1+\chi T(1+\lambda/2),\\
 m_{\TM}^2&=1+\chi T(1+\lambda/2)
 +\frac{3\lambda\chi U}{2(1+\chi)}.
\end{align}

To determine the reflection amplitudes through quadratic
order in susceptibility, we write
\[
 m_\sigma^2
 =1+a_\sigma\chi+c_\sigma\chi^2
 +O(\chi^3,\lambda^2),
\]
where
\begin{align*}
 a_{\TE}&=T(1+\lambda/2),
 &c_{\TE}&=0,\\
 a_{\TM}&=T+\frac{\lambda}{2}(T+3U),
 &c_{\TM}&=-\frac32\lambda U.
\end{align*}
The corresponding expansion of the decay rates is
\[
 m_\sigma
 =1+\frac{a_\sigma}{2}\chi
 +\left(\frac{c_\sigma}{2}
 -\frac{a_\sigma^2}{8}\right)\chi^2
 +O(\chi^3,\lambda^2).
\]

In the transformed description, the interface reflection
amplitudes in Eq.~\eqref{eq:r} take the form
\[
 r_{\TE}=\frac{1-m_{\TE}}{1+m_{\TE}},
 \qquad
 r_{\TM}=\frac{\bar\eps_t-m_{\TM}}
 {\bar\eps_t+m_{\TM}}.
\]
Expanding these expressions in powers of $\chi$,
\[
 r_\sigma=\chi f_\sigma+\chi^2g_\sigma+O(\chi^3),
\]
we obtain, through first order in $\lambda$,
\begin{align}
 f_{\TE}&=-\frac{T}{4}-\frac{\lambda T}{8},\\
 g_{\TE}&=\frac{T^2}{8}(1+\lambda),\\
 f_{\TM}&=\frac{2-T}{4}
 +\frac{\lambda}{8}(2T-1),\\
 g_{\TM}&=\frac{T^2}{8}-\frac14
 \nonumber\\
 &\quad+\lambda\left[
 \frac{3U}{8}+\frac{T(T+3U)}{8}-\frac14
 \right].
\end{align}

The reflection amplitude of a finite slab also depends
on propagation between its two interfaces. To account
for this contribution, we introduce
\[
 L=1-e^{-2pD},
 \qquad
 J=2pD e^{-2pD}.
\]
Using the expansion of $m_\sigma$, the propagation
factor within the slab becomes
\[
 1-e^{-2pDm_\sigma}
 =L+\frac12 a_\sigma\chi J+O(\chi^2).
\]
Substitution into Eq.~\eqref{eq:R} then gives
\begin{equation}
 R_\sigma
 =\chi f_\sigma L
 +\chi^2\left(
 g_\sigma L+\frac12 a_\sigma f_\sigma J
 \right)+O(\chi^3).
\end{equation}
The first contribution proportional to $\chi^2$
comes from the expansion of the interface reflection
amplitude, while the second accounts for the change
in the decay rate inside the slab.

Since $r_\sigma=O(\chi)$, the denominator in
Eq.~\eqref{eq:R}, which describes repeated reflections
within a slab, first modifies $R_\sigma$ at order
$\chi^3$. Its contribution to the interaction energy
therefore starts at order $\chi_s^4$. The same is
true of the second round trip across the vacuum gap.
Consequently, the energy through cubic order in
susceptibility is obtained from the first term in
the logarithmic expansion,
\[
 \ln(1-R_\sigma^2e^{-2p})
 =-R_\sigma^2e^{-2p}+O(\chi_s^4).
\]

Squaring the slab amplitude gives
\begin{align*}
 R_\sigma^2
 ={}&\chi^2 f_\sigma^2L^2\\
 &+\chi^3\left(
 2f_\sigma g_\sigma L^2
 +a_\sigma f_\sigma^2LJ
 \right)+O(\chi^4).
\end{align*}
The angular dependence of these terms can be collected
into six polynomials through the relations
\begin{align*}
 \sum_\sigma f_\sigma^2&=A+\lambda B,\\
 2\sum_\sigma f_\sigma g_\sigma&=C+\lambda E,\\
 \sum_\sigma a_\sigma f_\sigma^2&=M+\lambda N,
\end{align*}
where terms beyond first order in $\lambda$ are omitted.
Using the coefficients derived above, we find
\begin{align}
 A(T)&=\frac{T^2-2T+2}{8},\label{eq:angularA}\\
 B(T)&=\frac{-T^2+5T-2}{16},\label{eq:angularB}\\
 C(T)&=-\frac{T^3-T^2-T+2}{8},\label{eq:angularC}\\
 E(T)&=\frac{3(T+1)(T^2-4T+2)}{32},\label{eq:angularE}\\
 M(T)&=TA(T),\label{eq:angularM}\\
 N(T)&=-\frac{3(T^3-7T^2+8T-4)}{32}.\label{eq:angularN}
\end{align}

The sum over polarizations thus takes the compact form
\begin{align*}
 \sum_\sigma R_\sigma^2
 ={}&\chi^2(A+\lambda B)L^2\\
 &+\chi^3\bigl[(C+\lambda E)L^2\\
 &\qquad\quad +(M+\lambda N)LJ\bigr]\\
 &+O(\chi^4).
\end{align*}
To obtain the energy expansion in powers of the static
susceptibility, we must also include the frequency shift
in $\chi$ and the transformed integration measure.
In particular,
\[
 \chi^n=\chi_s^n h^n(1-n\lambda l)
 +O(\lambda^2\chi_s^n).
\]
Combining this factor with the Jacobian in
Eq.~\eqref{eq:jac} gives
\[
 (1+2\lambda)\chi^n
 =\chi_s^n h^n[1+\lambda(2-nl)]
 +O(\lambda^2\chi_s^n).
\]
The factors $2-nl$ therefore account for the combined
effects of the transformed measure and the frequency
dependence of the material response.

Introducing the integration measure
\[
 \dd\mu=\frac{p^2e^{-2p}}{4\pi^2}\dd p\,\dd t,
 \qquad p\in(0,\infty),\quad t\in[0,1],
\]
the four dimensionless coefficients appearing in
Eq.~\eqref{eq:weak} are
\begin{align}
 F_0&=\int\dd\mu\,h^2AL^2,\\
 F_1&=\int\dd\mu\,h^2L^2[(2-2l)A+B],\\
 F_2&=\int\dd\mu\,h^3(CL^2+MLJ),\\
 F_3&=\int\dd\mu\,h^3
 \big\{[(2-3l)C+E]L^2\nonumber\\
 &\hspace{27mm}+[(2-3l)M+N]LJ\big\}.
\end{align}
These expressions determine the quadratic and cubic
contributions to the conventional interaction energy,
as well as their respective linear corrections due
to Lorentz violation.

The pressure coefficients follow from the same integrals
by introducing an additional factor $2p$ in the
integrands and replacing the dimensional prefactor
$\hbar c/a^3$ by $\hbar c/a^4$.
Equivalently, they can be obtained by applying the
differential operator
\[
 3+D\partial_D-\Omega\partial_\Omega
\]
to each $F_i$. This follows from $P=-\partial_a\ee$,
since $D=d/a$ and $\Omega=a\omega_0/c$ vary with the
separation while $d$, $\omega_0$, and $\chi_s$ remain
fixed.

A useful check of the expansion is provided by the
conventional retarded half-space limit. In this case,
$\lambda=0$, $h=L=1$, and $J=0$. Using
\[
 \int_0^\infty p^2e^{-2p}\dd p=\frac14,
\]
the energy coefficients reduce to
\begin{align*}
 F_0&=\frac{1}{16\pi^2}\int_0^1 A(t^2)\dd t,\\
 F_2&=\frac{1}{16\pi^2}\int_0^1 C(t^2)\dd t.
\end{align*}
Evaluating these angular integrals gives
\[
 F_0=\frac{23}{1920\pi^2},
 \qquad
 F_2=-\frac{169}{13440\pi^2}.
\]
The same coefficients are recovered by integrating
the retarded atom--half-space expansion
\cite{Buhmann} over a dilute second half-space and
using the symmetry under interchange of the bodies.
This provides an independent check of the quadratic
and cubic contributions to the conventional
interaction energy.

\subsection{Strictly dilute limit}

We now examine the thickness dependence of the relative
response when $\chi_s\to0^+$. In this limit, only the
coefficients $F_0$ and $F_1$ contribute, and the energy
response reduces to $G_0=F_1/F_0$.

The key observation is that the angular integration
can be separated from the dependence on slab thickness.
Introducing the dimensionless radial variable
$y=p/\Omega$, we write
\[
 w_y(t)=\frac{1}{(1+y^2t^2)^2},
 \qquad
 \mathcal A=16A,\qquad
 \mathcal B=16B.
\]
Since $w_y=h^2$, the ratio of the linear and conventional
angular contributions at fixed radial momentum is
\begin{equation}
 g(y)=
 \frac{\displaystyle
 \int_0^1 w_y
 \left[
 2\mathcal A+\mathcal B
 -\frac{2\mathcal A y^2t^2}{1+y^2t^2}
 \right]\dd t}
 {\displaystyle\int_0^1w_y\mathcal A\dd t}.
\end{equation}
This function describes the relative response associated
with a given radial momentum after angular integration.

To simplify this expression, we use the identity
\[
 t\partial_t w_y
 =-\frac{4w_y y^2t^2}{1+y^2t^2}.
\]
The frequency-dependent contribution in the numerator
can therefore be integrated by parts:
\begin{align*}
 &\frac12\int_0^1\mathcal A t\partial_t w_y\,\dd t\\
 &\qquad=
 \frac12[t\mathcal A w_y]_0^1
 -\frac12\int_0^1w_y
 \partial_t(t\mathcal A)\dd t.
\end{align*}
Since $\mathcal A(1)=2$, the boundary term is $w_y(1)$.
Combining the remaining angular polynomials yields
\begin{equation}\label{eq:gy}
 g(y)=
 \frac{\displaystyle\int_0^1w_y\mathcal C\dd t+w_y(1)}
 {\displaystyle\int_0^1w_y\mathcal A\dd t},
 \qquad
 \mathcal C=4+3t^2-2t^4.
\end{equation}

The two limiting values of $g$ follow directly from
this expression. At $y=0$, the weight is uniform,
$w_0(t)=1$, and
\[
 \int_0^1\mathcal A\dd t=\frac{46}{15},
 \qquad
 \int_0^1\mathcal C\dd t=\frac{23}{5}.
\]
Consequently,
\[
 g(0)=\frac{42}{23}.
\]
In the opposite limit, $y\to\infty$, the angular
weight concentrates near $t=0$, where
$\mathcal C/\mathcal A=1$. More explicitly, changing
variables to $z=yt$ gives
\[
 \int_0^1w_y\mathcal A\dd t
 \sim\frac{\pi}{y}.
\]
Since $w_y(1)=O(y^{-4})$, the boundary contribution
vanishes relative to the denominator. We thus recover
\[
 \lim_{y\to\infty}g(y)=1.
\]

\medskip

To establish monotonicity between these two limits,
we consider the two terms in Eq.~\eqref{eq:gy}
separately. The first can be written as the normalized
angular average of the function
\[
 c(T)=\frac{\mathcal C}{\mathcal A}
 =\frac{4+3T-2T^2}{4-4T+2T^2},
 \qquad T=t^2.
\]
Specifically, we define
\[
 \bar c_y=
 \frac{\displaystyle\int_0^1
 w_y(t)\mathcal A(t)c(t^2)\dd t}
 {\displaystyle\int_0^1w_y(t)\mathcal A(t)\dd t}.
\]
Differentiating $c$ with respect to $T$ gives
\[
 \frac{\dd c}{\dd T}
 =\frac{T^2-16T+14}
 {2(T^2-2T+2)^2}.
\]
Thus $c(T)$ increases from unity to its maximum at
$T=8-5\sqrt2$, and then decreases slightly towards
$c(1)=5/2$. Although $c$ is not monotonic over the
entire angular interval, every level between $1$
and $3/2$ is crossed exactly once, from below to above.

At $y=0$, the normalized average is
$\bar c_0=3/2$. For $y>0$, the decreasing weight
$w_y(t)$ gives greater relative importance to small
$t$, where $c$ takes its lowest values.
To make this observation precise, let $t_*$ denote
the unique crossing at which $c(t_*^2)=3/2$.
Since
\[
 \int_0^1\mathcal A
 \left(c-\frac32\right)\dd t=0,
\]
we have
\begin{align*}
 &\int_0^1w_y\mathcal A
 \left(c-\frac32\right)\dd t\\
 &\quad=
 \int_0^1\mathcal A
 \left(c-\frac32\right)
 [w_y(t)-w_y(t_*)]\dd t
 \le0.
\end{align*}
The last inequality holds because the two factors
in the integrand have opposite signs on either side
of $t_*$. Therefore,
\[
 1<\bar c_y\le\frac32.
\]
In particular, $c(t^2)-\bar c_y$ has a unique zero
in the angular interval.

We can now determine the sign of the derivative of
$\bar c_y$ by differentiating its normalized integral.
This gives
\[
 \frac{\dd\bar c_y}{\dd y}
 =
 \frac{\displaystyle\int_0^1
 w_y\mathcal A(c-\bar c_y)
 \partial_y\ln w_y\,\dd t}
 {\displaystyle\int_0^1w_y\mathcal A\dd t},
\]
where
\[
 \partial_y\ln w_y(t)
 =-\frac{4yt^2}{1+y^2t^2}.
\]
For $y>0$, this last function decreases strictly
with $t$.

Let $t_y$ be the unique point satisfying
$c(t_y^2)=\bar c_y$. By construction,
\[
 \int_0^1w_y\mathcal A(c-\bar c_y)\dd t=0.
\]
We can therefore subtract the value of
$\partial_y\ln w_y$ at $t_y$ without changing the
integral, obtaining
\begin{align*}
 \frac{\dd\bar c_y}{\dd y}
 ={}&
 \frac{1}{\int_0^1w_y\mathcal A\dd t}
 \int_0^1w_y\mathcal A(c-\bar c_y)\\
 &\quad\times
 \left[
 \partial_y\ln w_y(t)
 -\partial_y\ln w_y(t_y)
 \right]\dd t.
\end{align*}
For $t<t_y$, the first factor in parentheses is
negative and the difference in square brackets
is positive. For $t>t_y$, their signs are reversed.
Their product is therefore nonpositive throughout
the integration interval and strictly negative on
sets of nonzero measure. It follows that
\[
 \frac{\dd\bar c_y}{\dd y}<0,
 \qquad y>0.
\]

The second term in Eq.~\eqref{eq:gy} is
\[
 \frac{w_y(1)}{\int_0^1w_y\mathcal A\dd t}
 =
 \left[
 \int_0^1\mathcal A
 \frac{w_y(t)}{w_y(1)}\dd t
 \right]^{-1}.
\]
Since
\[
 \frac{w_y(t)}{w_y(1)}
 =\left(\frac{1+y^2}{1+y^2t^2}\right)^2
\]
increases strictly with $y$ for $0\le t<1$,
this second term also decreases. Combining the
two contributions establishes
\[
 g'(y)<0,\qquad
 1<g(y)<\frac{42}{23},
 \qquad 0<y<\infty.
\]

\medskip

Having established the momentum dependence of the
angular response, we now determine how the slab
thickness modifies its contribution to the full
interaction. The dilute energy response can be
written as the normalized radial average
\[
 G_0(D,\Omega)=
 \frac{\displaystyle\int_0^\infty
 W_D(p)g(p/\Omega)\dd p}
 {\displaystyle\int_0^\infty W_D(p)\dd p},
\]
with the positive weight
\begin{equation}
 W_D(p)=p^2e^{-2p}L^2
 \int_0^1w_{p/\Omega}\mathcal A\dd t.
\end{equation}
All the thickness dependence of this weight is
contained in $L^2=(1-e^{-2pD})^2$.

At fixed $\Omega$, differentiation with respect
to $D$ gives
\[
 \partial_D W_D(p)=W_D(p)K_D(p),
\]
where
\[
 K_D(p)=\partial_D\ln L^2
 =\frac{4p}{e^{2pD}-1}.
\]
Introducing the normalization
\[
 \mathcal Z_D=\int_0^\infty W_D(p)\dd p,
\]
the derivative of the relative energy response is
\[
 \partial_DG_0
 =\frac{1}{\mathcal Z_D}
 \int_0^\infty W_D(p)
 [g(p/\Omega)-G_0]K_D(p)\dd p.
\]
The differentiation is justified at fixed positive
$D$ because $K_D(p)\le2/D$, while the radial weight
decays exponentially at large $p$.

To establish the sign of this derivative, we
substitute the integral expression for $G_0$
and symmetrize with respect to the radial variables
$p$ and $p'$. The result is
\begin{equation}\label{eq:cov}
 \begin{split}
 \partial_DG_0
 ={}&\frac{1}{2\mathcal Z_D^2}
 \int_0^\infty\dd p\int_0^\infty\dd p'\,
 W_D(p)W_D(p')\\
 &\times
 [g(p/\Omega)-g(p'/\Omega)]\\
 &\times[K_D(p)-K_D(p')].
 \end{split}
\end{equation}

Both $g(p/\Omega)$ and $K_D(p)$ decrease strictly
with $p$ for positive finite $D$ and $\Omega$. For the latter,
write $K_D=(2/D)x/(e^x-1)$ with $x=2pD$; the derivative of
$x/(e^x-1)$ is negative for $x>0$.
Consequently, if $p>p'$, both differences in the
integrand are negative, while if $p<p'$, both are
positive. Their product is thus nonnegative
throughout the integration domain and strictly
positive for $p\ne p'$. Since the radial weight
is positive, Eq.~\eqref{eq:cov} implies
\[
 \partial_DG_0>0.
\]

This result has a simple physical interpretation.
At small thicknesses, the factor $L^2$ behaves as
$4p^2D^2$, giving greater relative weight to large
radial momenta. As $D$ increases, this factor
saturates, reducing the relative contribution of
these momenta. Since $g(p/\Omega)$ decreases with
$p$, the resulting redistribution of the radial
weight increases the dilute energy response.

For the pressure, the radial weight contains an
additional factor $p$, independent of $D$.
Its logarithmic derivative with respect to
thickness is therefore again $K_D(p)$, and the
same argument applies without modification.
We thus obtain
\[
 \partial_D\left(\lim_{\chi_s\to0^+}G_E\right)>0,
 \qquad
 \partial_D\left(\lim_{\chi_s\to0^+}G_P\right)>0.
\]
Moreover, because both response coefficients are
normalized averages of $g(p/\Omega)$, they satisfy
\[
 1<\lim_{\chi_s\to0^+}G_E<\frac{42}{23},
 \qquad
 1<\lim_{\chi_s\to0^+}G_P<\frac{42}{23},
\]
for finite positive $D$ and $\Omega$.

This establishes the dilute-limit result stated
in Sec.~\ref{sec:numerics}. The susceptibility
limit is taken first. At fixed positive $D$,
the subsequent nonretarded and retarded limits
give the common values $1$ and $42/23$, respectively.
In these two limiting regimes the response is
independent of thickness. The monotonic thickness
dependence at finite retardation therefore arises
from the redistribution of contributions across
the momentum spectrum.

\section{Green-tensor check}\label{app:green}

In this appendix we obtain the quadratic and cubic contributions
to the interaction energy using a Born expansion of the
electromagnetic Green tensor. This provides an independent
derivation of the coefficients in Appendix~\ref{app:weak},
following the weak-coupling approach of
Refs.~\cite{Milton,Buhmann}.

The Euclidean electric-field operator is
\[
 \mathcal M=\nabla\times\bm\nu\nabla\times
 +s^2\bm\epsilon,
\]
where $\bm\nu=\Id-\K$ and $\bm\epsilon=\eps\Id+\K$.
We separate the vacuum contribution $\mathcal M_v$ from
the dielectric response of the slabs:
\[
 \mathcal M=\mathcal M_v+\mathcal V_1+\mathcal V_2,
 \qquad
 \mathcal V_j=s^2\chi_j\Theta_j\Id,
\]
where $\Theta_j$ is the indicator function of slab $j$.
The vacuum Green tensor is
$\mathbb G_v=\mathcal M_v^{-1}$, and we introduce the
rescaled tensor $\bm\Gamma=s^2\mathbb G_v$.

Fourier transforming parallel to the interfaces and inverting
the vacuum operator in the normal momentum gives the spatial
propagation kernel. With $z_-=z-z'$ and the transverse momentum
chosen along $x$, the result is
\begin{equation}\label{eq:Green}
\begin{aligned}
 \bm\Gamma(k,z_-)&=\begin{pmatrix}
 X_m \mathcal P_{\TM}&0&g_m\\
 0&Y_m \mathcal P_{\TE}&0\\
 g_m&0&-Z_m \mathcal P_{\TM}
 \end{pmatrix}\\
 &\quad+\frac{\delta(z_-)}{e_{z,0}}
 \hat{\bm z}\hat{\bm z}^{T},
\end{aligned}
\end{equation}
where $\mathcal P_\sigma=\exp(-q_{0,\sigma}|z_-|)$ and 
$g_m=iC_m\operatorname{sgn}(z_-)\mathcal P_{\TM}$.

The coefficients associated with the two polarization channels are
\begin{align*}
 Y_m&=\frac{s^2}{2\nu_tq_{0,\TE}},&
 X_m&=\frac{q_{0,\TM}}{2e_{t,0}},\\
 Z_m&=\frac{e_{t,0}k^2}{2e_{z,0}^2q_{0,\TM}},&
 C_m&=\frac{k}{2e_{z,0}},
\end{align*}
and satisfy $C_m^2=X_mZ_m$.

The origin of the contact term in Eq.~\eqref{eq:Green}
can be seen directly from the $zz$ component of the
inverse operator in momentum space. Denoting the normal
momentum by $\ell$, we have
\[
 s^2(\mathcal M_v^{-1})_{zz}(k,\ell)
 =\frac{1}{e_{z,0}}
 -\frac{e_{t,0}k^2}
 {e_{z,0}^2(\ell^2+q_{0,\TM}^2)}.
\]
The first term is independent of $\ell$ and therefore
produces a delta function upon Fourier transformation.
Although this longitudinal contact term vanishes between
separated slabs, it contributes when two scattering points
coincide within the same slab.

To expand the interaction energy, we introduce
$\mathcal A_j=\mathbb G_v\mathcal V_j$.
The subtraction of the isolated-slab energies removes all
terms involving only one of the two perturbations.
Expanding the logarithmic determinant and using the
cyclicity of the trace gives
\begin{align}
 A\ee^{[2]}&=-\frac{\hbar}{2\pi}\int\dd\xi\,
 \Tr(\mathcal A_1\mathcal A_2),\\
 A\ee^{[3]}&=\frac{\hbar}{2\pi}\int\dd\xi\,
 \Tr(\mathcal A_1^2\mathcal A_2+
      \mathcal A_1\mathcal A_2^2).
\end{align}
Here $A$ is the transverse area, and the superscripts
$[2]$ and $[3]$ denote the total degree in the
susceptibilities. The traces involve both integration over
the scattering coordinates and contraction of the field
components.

The quadratic contribution describes propagation between
one point in each slab. The cubic contribution involves
three scattering points, two of which belong to the same
slab. To simplify the corresponding tensor contractions,
we introduce
\begin{align*}
 W_{\TE}=V_{\TE}&=Y_m,\quad W_{\TM}=X_m+Z_m,\\
 V_{\TM}&=X_m-Z_m.
\end{align*}
For either polarization, we also write
\[
\begin{gathered}
 q=q_{0,\sigma},\\
 L_j=1-e^{-2qd_j},\qquad
 J_j=2qd_j e^{-2qd_j}.
\end{gathered}
\]

Consider first two scattering points at $-x$ and $a+y$,
with $0\le x\le d_1$ and $0\le y\le d_2$.
Their separation is $a+x+y$, so the normal-coordinate
integration gives
\[
 \int_0^{d_1}\dd x\int_0^{d_2}\dd y\,
 e^{-2q(a+x+y)}
 =\frac{e^{-2qa}L_1L_2}{4q^2}.
\]
For the cubic term, an additional point $-x'$ lies
inside slab 1. The total propagation distance around
the scattering loop becomes
\[
 2[a+y+\max(x,x')].
\]
Splitting the integration domain into $x>x'$ and $x<x'$
gives
\begin{align*}
 &\int_0^{d_1}\dd x\int_0^{d_1}\dd x'\,
 e^{-2q\max(x,x')}\\
 &\qquad=2\int_0^{d_1}x e^{-2qx}\dd x
 =\frac{L_1-J_1}{2q^2}.
\end{align*}
This identity accounts for the different thickness
dependence of the cubic contribution.

The tensor contractions can be evaluated directly from
Eq.~\eqref{eq:Green}. Away from coincidence, the TM block
has rank one because $C_m^2=X_mZ_m$. It can therefore be
written in terms of the vectors
$(\sqrt{X_m},\pm i\sqrt{Z_m})^T$.
Their bilinear products give the factors $W_{\TM}$
and $V_{\TM}$ introduced above. The longitudinal contact
term contributes the additional contraction
$Z_mW_{\TM}/e_{z,0}$.

Combining the spatial integrations and tensor contractions,
and removing the susceptibility factors, we obtain the
kernels per unit transverse area
\begin{align}
 I_\sigma^{[2]}
 &=\frac{e^{-2qa}W_\sigma^2L_1L_2}{4q^2},
 \label{eq:greenquadratic}\\
 I_{\sigma,1}^{[3]}
 &=\frac{e^{-2qa}W_\sigma^2V_\sigma
 (L_1-J_1)L_2}{4q^3},
 \label{eq:greencubic}\\
 I_{c,1}^{[3]}
 &=\frac{e^{-2q_{0,\TM}a}Z_mW_{\TM}L_1L_2}
 {4e_{z,0}q_{0,\TM}^2}.
 \label{eq:greencontact}
\end{align}
The index 1 indicates that two scattering points lie in
slab 1; the remaining cubic contribution follows by
interchanging the slabs. Equation~\eqref{eq:greencontact}
uses the TM decay rate in $L_j$ and represents the
contribution from the contact term.

After integrating over the azimuthal angle, the quadratic
and cubic interaction energies per unit area become
\begin{align*}
 \ee^{[2]}
 &=-\frac{\hbar}{4\pi^2}\int\dd\xi\,k\dd k\,
 \chi_1\chi_2\sum_\sigma I_\sigma^{[2]},\\
 \ee^{[3]}
 &=\frac{\hbar}{4\pi^2}\int\dd\xi\,k\dd k
 \bigg[
 \chi_1^2\chi_2
 \left(\sum_\sigma I_{\sigma,1}^{[3]}
 +I_{c,1}^{[3]}\right)\\
 &\hspace{35mm}+(1\leftrightarrow2)
 \bigg].
\end{align*}

We now compare these results with the expansion obtained
from the reflection amplitudes in Appendix~\ref{app:weak}.
For identical slabs, we return to the transformed
variables of Sec.~\ref{sec:bounds} and introduce the
dimensionless coefficients
\[
 w_\sigma=\frac{W_\sigma}{q},\qquad
 v_\sigma=\frac{V_\sigma}{q},\qquad
 z_m=\frac{Z_m}{q}.
\]
Through first order in $\lambda$, their explicit
expressions are
\begin{align*}
 w_{\TE}=v_{\TE}&=\frac{T}{2}(1+\lambda/2),\\
 w_{\TM}&=\frac{2-T+\lambda(T-1/2)}{2},\\
 v_{\TM}&=\frac{T+\lambda(T+3U)/2}{2},\\
 z_m&=\frac{U}{2}(1-\lambda).
\end{align*}
Substitution into Eqs.~\eqref{eq:greenquadratic}--
\eqref{eq:greencontact}, with $L_1=L_2=L$ and
$J_1=J_2=J$, gives the identities
\begin{align}
 A+\lambda B
 &=\frac14\sum_\sigma w_\sigma^2,\\
 C+\lambda E
 &=-\frac12\left(
 \sum_\sigma w_\sigma^2v_\sigma
 +\frac{z_mw_{\TM}}{e_{z,0}}\right),\\
 M+\lambda N
 &=\frac12\sum_\sigma w_\sigma^2v_\sigma.
\end{align}
These relations reproduce exactly the six angular
polynomials $A$, $B$, $C$, $E$, $M$, and $N$ obtained
in Eqs.~\eqref{eq:angularA}--\eqref{eq:angularN}
of Appendix~\ref{app:weak}.
In particular, the longitudinal contact term supplies
part of the cubic coefficient $C+\lambda E$.
It survives the subtraction of the isolated-slab
energies because it belongs to a scattering loop
involving both bodies.

As a further check, the spatial kernels were evaluated
by direct quadrature of the Green-tensor products.
Integration in the original physical frequency and
momentum variables, followed by differentiation with
respect to $\lambda$, also reproduces the four
coefficients $F_0,\ldots,F_3$ obtained in the
transformed description. Thus the scattering and
Green-tensor formulations yield the same interaction
energy through cubic order in the susceptibility and
linear order in the background, under the fixed-material
assumption of Eq.~\eqref{eq:constit}.

\section*{Statements and Declarations}
\paragraph{Funding.} No specific funding was received for this work.
\paragraph{Data availability.} The numerical data supporting the results,
including the parameter grid and the data underlying the figures, are
available from the corresponding author upon reasonable request.
\paragraph{Code availability.} The numerical programs, figure-generation
scripts, and validation records are available from the corresponding author
upon reasonable request.
\paragraph{Competing interests.} The author declares no competing financial
or non-financial interests relevant to this work.
\paragraph{Use of artificial intelligence.} OpenAI ChatGPT (OpenAI; GPT-6 Astra Pro and GPT-6.2) was used during
manuscript preparation for language and structural editing,
literature synthesis, and independent consistency checks of
selected algebraic derivations supplied by the author.  The author
specified the assumptions, conventions, and calculations to be
checked and evaluated the resulting suggestions against the original
derivations and the cited literature.  All scientific arguments,
calculations, interpretations, and final wording were independently
reviewed by the author, who takes full responsibility for the
manuscript.

\begingroup
\small
\ifspringer\else\setlength{\bibsep}{1.5pt}\fi

\endgroup
\end{document}